\documentclass[
 amsmath,amssymb,
 aps, pra, reprint,
 superscriptaddress,
 longbibliography
]{revtex4-2}

\usepackage{graphicx}
\usepackage{bm}
\usepackage{booktabs}
\usepackage{xcolor}
\usepackage[utf8]{inputenc}
\usepackage[T1]{fontenc}
\usepackage{mathptmx}
\usepackage[colorlinks=true,linkcolor=blue,citecolor=blue,urlcolor=blue]{hyperref}

\renewcommand{\thesection}{\arabic{section}}

\renewcommand{\thetable}{\arabic{table}}
\renewcommand{\figurename}{Fig.}
\renewcommand{\tablename}{Table}
\makeatletter
\renewcommand{\p@subsection}{\thesection.}
\def\fnum@figure{\textbf{\figurename~\thefigure}}
\def\fnum@table{\textbf{\tablename~\thetable}}
\makeatother

\newcommand{\Vth}{V_{\mathrm{th}}}
\newcommand{\Vbar}{\bar{V}}
\newcommand{\Tw}{T_{w}}
\newcommand{\Tatt}{T_{\mathrm{att}}}
\newcommand{\Rpair}{R_{\mathrm{pair}}}

\begin{document}
\raggedbottom

\title{Inverse design of a nanophotonic atom--cavity interface for photonic entanglement links}

\author{Nathaniel Morrison}
\affiliation{Department of Physics, University of California, Berkeley, CA 94720, USA}
\author{Ian Christen}
\affiliation{Department of EECS, University of California, Berkeley, CA 94720, USA}
\author{Runjiu Jiang}
\affiliation{Department of Physics, University of California, Berkeley, CA 94720, USA}
\author{Makayla Hu}
\affiliation{Department of Engineering Science, University of California, Berkeley, CA 94720, USA}
\author{Xujia He}
\affiliation{Department of Physics, University of California, Berkeley, CA 94720, USA}
\author{Aziza Suleymanzade}
\affiliation{Department of Physics, University of California, Berkeley, CA 94720, USA}
\author{Eric Y. Ma}
\email{eric.y.ma@berkeley.edu}
\affiliation{Department of Physics, University of California, Berkeley, CA 94720, USA}
\affiliation{Department of EECS, University of California, Berkeley, CA 94720, USA}
\affiliation{Lawrence Berkeley National Laboratory, Berkeley, CA 94720, USA}

\begin{abstract}
Heralding entanglement by two-photon interference is among the most widely used ways to link remote atoms. For such protocols, rate and fidelity are set by the efficiency of photon collection and the visibility of the interference. Arrays of nanophotonic cavities are a promising architecture for the atom--photon interfaces of such links. Here we show numerically that performance can be improved by high-degree-of-freedom inverse design accounting for realistic factors such as thermal spread in atomic positions, multiple-excitation events, and detector gating. We optimize nanobeam cavities to directly maximize the photon-pair rate at a fixed effective Hong--Ou--Mandel visibility $\bar{V}$, and vice versa, with the geometry, thermal cloud, and emission dynamics in the objective. At visibility goals between 0.95 and 0.99, we improve pair production rate by 23\%--34\% over hand-tuned conventional cavities. Likewise, at rate targets between $10^{4}$ and $10^{5}$ pairs per second, we reduce $1-\bar{V}$ by 15\%--35\%. All designs obey rigorous fabrication constraints. These results position photonic inverse design as a powerful tool for optimizing quantum networking performance.
\end{abstract}

\maketitle

\section{Introduction}

Neutral atoms in optical tweezer arrays are a leading platform for quantum computing~\cite{saffman2010,ebadi2021,evered2023,bluvstein2024}. Photonic links can generate entanglement between atoms in spatially distant nodes~\cite{kimble2008,duan2010,monroe2014,wehner2018,covey2023}. In two-photon schemes, each atom emits a photon entangled with its internal state, and detecting both photons after a beam splitter heralds entanglement between the atoms~\cite{barrett2005}. Remote entanglement has been demonstrated in this way with atoms and ions in free space~\cite{hofmann2012,rosenfeld2017,stephenson2020,vanleent2022} and with solid-state emitters~\cite{bernien2013,hensen2015}. Nanophotonic interfaces have also been used to entangle via state-dependent reflection~\cite{knaut2024}. However, the rate of these links remains limited by the inefficient collection of the emitted photons.

Collection efficiency can be improved by resonant enhancement~\cite{purcell1946,reiserer2015}. 1D photonic-crystal nanobeams thus provide a compact platform to couple atoms with optical modes~\cite{thompson2013,tiecke2014,goban2014,samutpraphoot2020,dordevic2021}. Microfabricated arrays of such interfaces could run many links in parallel~\cite{dordevic2021,huie2021}. Conventional cavity design relies on sweeps of a small set of parameters---global changes to hole size, pitch, defect location, etc. Better cavities for particular tasks may be found outside this restricted design space.

Gradient-based inverse design allows large numbers of parameters to be optimized simultaneously, offering far more design freedom than parameter sweeps~\cite{jensen2011,sigmund2013,molesky2018,hughes2018,christiansen2021}. Inverse design has seen great success in photonics, generating nonintuitive devices which nonetheless outperform human-designed counterparts~\cite{piggott2015,sell2017,minkov2020}. Its usefulness, however, depends on an objective that captures the requirements of the application~\cite{lin2016,sitzmann2018,chakravarthi2020,lin2021,morrisonPhysicsAgnosticInverseDesign2024,morrisonEfficiencyMachineLearning2025,morrisonRapidInverseDesign2025}. When optimizing the geometry of an atom--cavity interface in an entanglement link, the objective must capture how the geometry affects not only the cavity mode but also the thermal motion of the atom within its tweezer and the emission dynamics during and after the excitation pulse.

\begin{figure*}[!t]
\centering
\includegraphics[width=\textwidth]{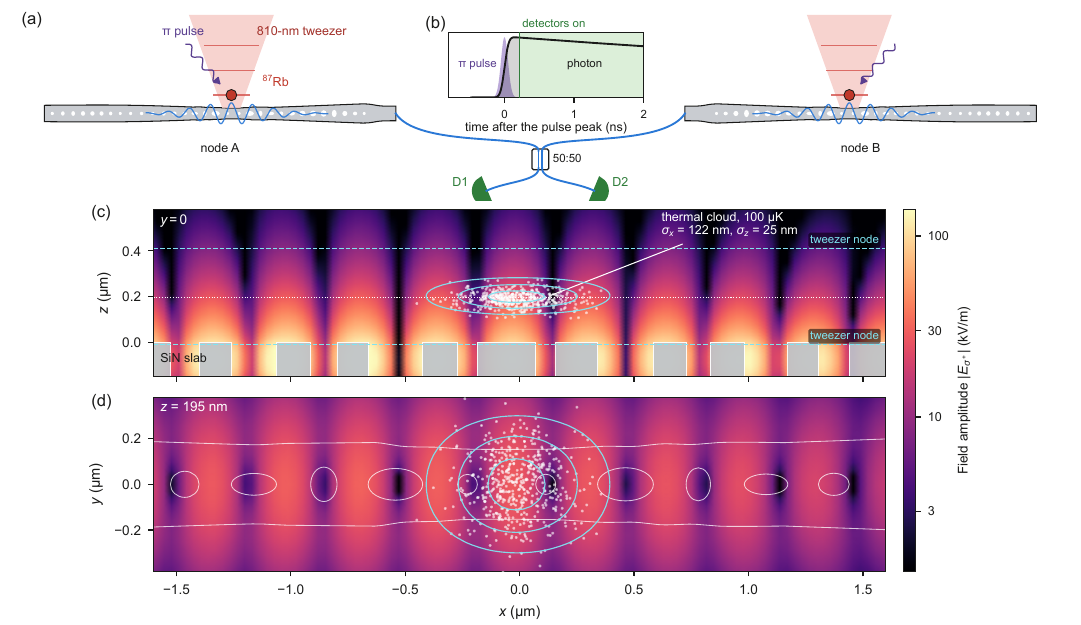}
\caption{\label{fig:concept}Atom--cavity node and link. (a)~Two $^{87}$Rb atoms trapped above SiN photonic-crystal nanobeams (design A, top view to scale) by reflected 810-nm tweezers (red lines are standing wave fringes) and excited by a 120-ps $\pi$ pulse every $5~\mu$s. The photons are combined on a 50:50 fiber coupler. (b)~Atom emission profile at the cavity's mean cooperativity: pulse intensity and temporal profile of the photon emitted by the atom. The detectors are on (green) from 216~ps after the pulse peak, three standard deviations of the pulse's field envelope, where the pulse intensity has fallen to $e^{-9}\approx1.2\times10^{-4}$ of its peak. (c)~The atom above design A in the vertical plane along the beam axis ($y=0$): $\sigma^{+}$ component $|E_{\sigma^+}|$ of the single-photon electric field of the cavity mode [Eq.~(\ref{eq:g})], the SiN slab (gray), contours of the thermal distribution at one, two, and three standard deviations, the nodes of the tweezer standing wave at the surface and 420~nm above it (dashed), and atoms drawn from the thermal cloud at $100~\mu$K, which the standing wave compresses vertically. (d)~The same in the horizontal plane 195~nm above the slab [dotted line in (c)], with the outline of the beam and its holes.}
\end{figure*}

For instance, enhancement from the cavity field varies strongly across the thermal distribution of trapped atoms. As a result, the motion of the atom changes the decay rate from shot to shot or cavity to cavity. The resulting variation in the photon lifetime reduces the interference visibility~\cite{hong1987} and limits the fidelity of the heralded state~\cite{barrett2005}. Moreover, a faster decay makes it more likely that the atom emits during the excitation pulse, and a second excitation can be detrimental when attempting to entangle qubits already carrying quantum information~\cite{fischer2016,gustin2018}. An objective that simply maximizes the collection efficiency~\cite{goto2019} therefore does not fully capture the indistinguishability that a heralded link requires. A single, higher-level figure of merit that includes these effects allows the algorithm to resolve the trade-offs needed to fully optimize photonic-crystal performance for atom--cavity interfaces.

In this work, we optimize SiN nanobeam cavities directly for maximal photon-pair production rate at various fixed interference visibilities, and then invert the design goal, creating additional cavities to maximize visibility at particular production rate goals. The trap, the thermal cloud, and the emission dynamics are included in the objective. Starting from conventional cavities hand-tuned with a reduced analytic model of the emission, inverse designs reach visibilities of 0.99, 0.97, and 0.95 at pair rates between $2.0\times10^{4}$ and $7.0\times10^{4}$~s$^{-1}$, 23\%--34\% above hand-tuned equivalents. The maximal visibility campaigns likewise find $1-\Vbar$ 15\%--35\% lower than hand-tuned designs, at rate targets up to $10^{5}$~s$^{-1}$. The designs satisfy an 80-nm minimum feature size throughout optimization and show good predicted robustness to fabrication errors.

\section{Model and Design Objective}

\subsection{Physical Context}

We consider nodes that each contain a single $^{87}$Rb atom above a suspended 150-nm-thick SiN nanobeam patterned with holes (Fig.~\ref{fig:concept}). The cavity is coupled to an output waveguide through a weak front mirror. The cavity is resonant with the D2 line at 780.24~nm, and we assume a non-designable waveguide-to-fiber efficiency of $\eta_{\mathrm{fib}}=0.97$, as demonstrated, for example, with adiabatic tapered-fiber couplers to SiN waveguides~\cite{tiecke2015}, representing inefficiencies that cannot be changed by tuning the cavity. The atom is trapped $\sim$200~nm above the beam by an 810-nm, 1-mW tweezer with a waist of $0.9~\mu$m. The tweezer light reflects off the beam and forms a standing wave [Fig.~\ref{fig:concept}(c)]. The standing wave confines the atom tightly in the vertical direction: at $100~\mu$K, the 1.63-mK trap gives approximately Gaussian position distributions with widths of 122, 118, and 25~nm along the beam, across it, and vertically, respectively [Figs.~\ref{fig:concept}(c) and \ref{fig:concept}(d)]. The tweezer field and atomic distribution are recalculated for each geometry.

The coupling $g(\mathbf r)$ is determined by the right-circularly polarized $\sigma^{+}$ cavity field and the dipole moment $d$ of the D2 cycling transition~\cite{steck2001},
\begin{equation}
\begin{aligned}
g(\mathbf{r})=\sqrt{\frac{d^2\omega|E_{\sigma^+}|^2}{2\hbar\epsilon_0\int\epsilon_r|E|^2dV}},
\end{aligned}
\label{eq:g}
\end{equation}
where $\omega$ is the D2 line angular frequency, $E_{\sigma^+}=(E_x-iE_y)/\sqrt{2}$, and $\epsilon_r$ is the local relative permittivity. With the cavity linewidth $\kappa$, the free-space decay rate $\gamma=2\pi\times6.07$~MHz, and the waveguide fraction $\beta=\kappa_{\mathrm{wg}}/\kappa$, the cooperativity, the atomic decay rate, and the collection efficiency are given by
\begin{equation}
\begin{aligned}
C(\mathbf r)&=\frac{4g(\mathbf r)^2}{\kappa\gamma},\\
\Gamma(\mathbf r)&=\gamma[1+C(\mathbf r)],\\
\eta(\mathbf r)&=\beta\,\frac{C(\mathbf r)}{1+C(\mathbf r)}\,\eta_{\mathrm{fib}}.
\end{aligned}
\label{eq:node}
\end{equation}
The inverse-designed devices remain in the bad-cavity regime ($4g/\kappa\leq0.12$). The cavity field decays exponentially above the nanobeam, and the cavity mode standing wave has a node spacing of $\sim$305--330~nm, with small variance between designs. Because the cooperativity scales with the square of the field, the characteristic $1/e$ decay corresponds to a distance of only 70--90~nm above the beam. Over the thermal cloud it therefore varies by more than an order of magnitude (Supplement 1, Section S9).

\subsection{Photon Interference and Pair Rate}

\begin{figure*}[t]
\centering
\includegraphics[width=\textwidth]{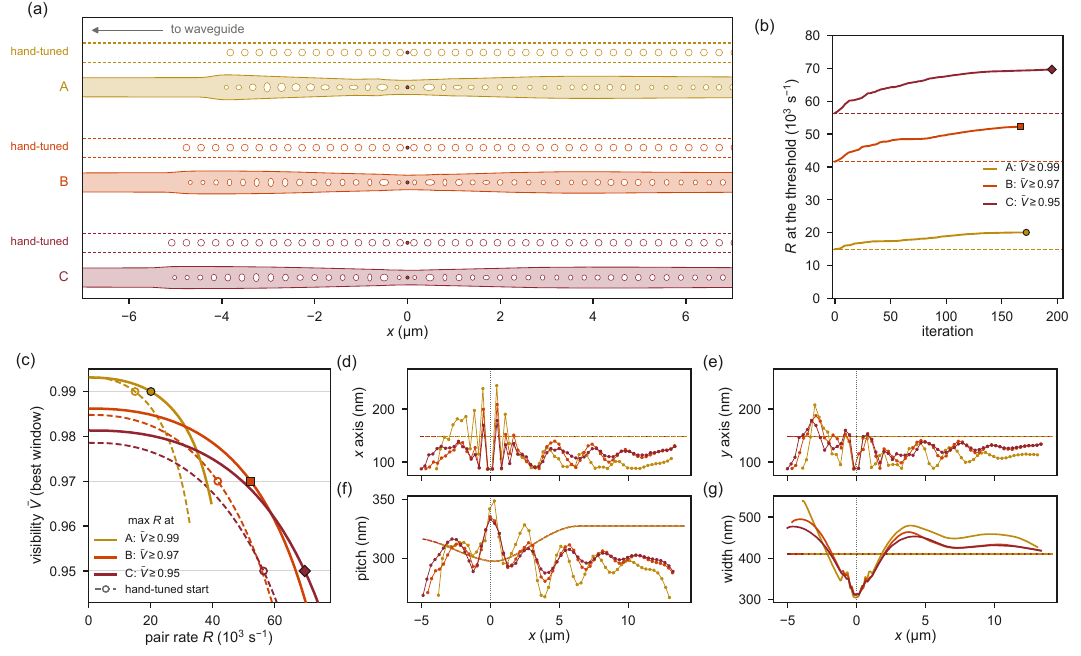}
\caption{\label{fig:designs}Designs for a fixed visibility threshold. (a)~Designs A--C, each below the hand-tuned cavity it starts from (dashed outline), within $7~\mu$m of the atom. Red dots mark the atom positions. The output waveguides extend to the left. (b)~Objective function [Eq.~(\ref{eq:objectiveMaxRate})] per iteration; dashed lines show the hand-tuned starts. (c)~Visibility versus pair rate for A--C (solid) and their hand-tuned starts (dashed), taking at each rate the best window up to 30~ns. Filled markers show A--C at their thresholds, and open circles the hand-tuned starts at the same thresholds; faint lines mark the thresholds. (d)--(g)~Hole axes along $x$ (d) and $y$ (e), lattice pitch (f), and beam width (g) versus position along the beam, measured from the atom position (dotted line), for the designs (solid) and the hand-tuned starts (dashed).}
\end{figure*}

\begin{figure*}[t]
\centering
\includegraphics[width=\textwidth]{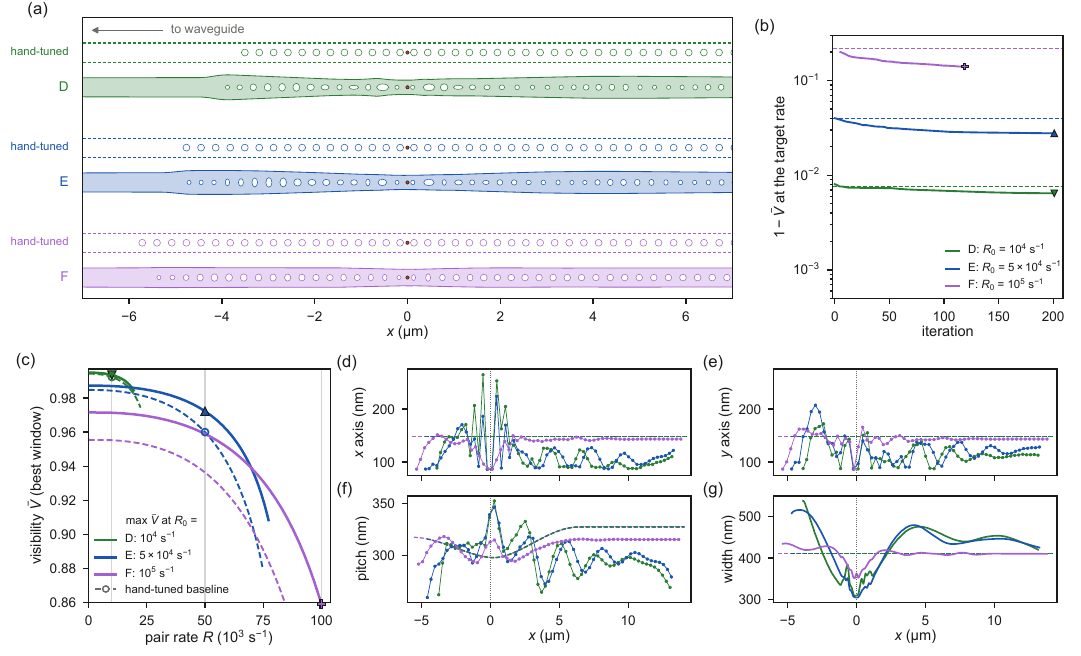}
\caption{\label{fig:fixedrate}Designs for a fixed pair production rate. (a)~Designs D--F, each below its hand-tuned baseline (dashed outline), within $7~\mu$m of the atom. Red dots mark the atom positions. The output waveguides extend to the left. (b)~Objective function [Eq.~(\ref{eq:objectiveMaxVis})] per iteration; dashed lines show the hand-tuned baselines. (c)~Visibility versus pair rate for D--F (solid) and their hand-tuned baselines (dashed), as in Fig.~\ref{fig:designs}(c). Filled markers show D--F at their target rates, and open circles the hand-tuned baselines of D and E at the same rates; the baseline of F lies below the plotted range. Faint lines mark the target rates. (d)--(g)~Hole axes along $x$ (d) and $y$ (e), lattice pitch (f), and beam width (g) versus position along the beam, as in Fig.~\ref{fig:designs}.}
\end{figure*}

In our simulations, both atoms are driven by a $\tau_p=120$~ps FWHM Gaussian $\pi$ pulse, right-circularly polarized at the D2 frequency. We assume polarization purity across the atomic cloud for the duration of the pulse (Supplement 1, Section S7 evaluates this assumption), and an attempt period of $\Tatt=5~\mu$s accounting for the time needed to reset the atom after each attempt~\cite{vanleent2022,young2022,sinclair2025}. After excitation, the atoms spontaneously decay either into the cavity or into free space. If they decay into the cavity and the cavity decays into the waveguide, the photons travel along waveguides, couple into fibers, and are combined on a 50:50 fiber coupler with a detector at each output, all of which are external to the simulation. Both detectors are gated on $t_g=216$~ps after the pulse peak, three standard deviations of the pulse's field envelope (intensity $e^{-9}\approx1.2\times10^{-4}$ of its peak) to exclude the excitation photons from the detected signal. In practice, additional suppression by polarization, spatial-mode, or spectral filtering may be necessary~\cite{uppu2020,ding2016} [Fig.~\ref{fig:concept}(b)]. The gate discards a fraction $1-e^{-2\Gamma t_g}$ of the pairs, 3\%--16\% for the cavities we present, and is long compared with the 4--16-ps timing jitter of superconducting detectors~\cite{korzh2020,esmaeilzadeh2020}. A later gate lowers the optimal cooperativity (Supplement 1, Section S4).

We accept coincidences, one click at each detector, with arrival-time differences $|\tau|\leq\Tw$, and average over the thermal cloud. Two photons that do not interfere give such a coincidence with probability 1/2. Two-photon interference (the Hong--Ou--Mandel effect) suppresses coincidences, completely at $\tau=0$ and partially at larger delays when the photon shapes differ. For photons detected after $t_g$, we define $N_{\mathrm{ref}}(\Tw)$ as the coincidence probability per attempt in the absence of interference, and $N_{\mathrm{int}}(\Tw)$ as the reduction due to interference, weighted by the probability $c_ic_j$ that neither atom leaves a which-path record,
\begin{equation}
\begin{aligned}
N_{\mathrm{ref}}(\Tw)
&=\frac12\sum_{ij}w_iw_j\eta_i\eta_j
\int_{-\Tw}^{\Tw}P_{ij}\,d\tau,\\
N_{\mathrm{int}}(\Tw)
&=\frac12\sum_{ij}w_iw_j\eta_i\eta_j\,c_ic_j
\int_{-\Tw}^{\Tw}H_{ij}\,d\tau,
\end{aligned}
\label{eq:counts}
\end{equation}
where $i$ indexes sampled positions within the atomic thermal cloud, $w_i$ the probability of the atom being in position $i$, $c_i=(1-q_i)s_i$, and $P_{ij}(\tau)$ and $H_{ij}(\tau)$ are the coincidence density and the interference term of photons that are emitted by atoms at positions $i$ and $j$ and detected after the gate. Both are computed with the atom--cavity master equation for the full pulse (Supplement 1, Section S2).

The weight $c_i$ is the probability that atom $i$ avoids two errors which leave a record of which node emitted at which time. In two-click protocols, with either time-bin or photon-number encoding, such a record removes the coherence of the heralded entangled state. However, it does not change the photon counts, necessitating the inclusion of this error factor. Here, $q_i$ is the fraction of detected photons from atom $i$ that come from a double-excitation event: the atom absorbs a photon during the pulse, emits, then absorbs a second photon before the pulse ends. Similarly, $s_i$ is the probability that an atom prepared in the other qubit state, $|F=1,m_F=1\rangle$, ends the attempt in that state without a jump. Light can be scattered from this state by the pulse through $|F'=2,m_{F'}=2\rangle$, which lies 6.57~GHz above the carrier, or the state can be transferred to $|F=2,m_F=1\rangle$. The pair rate and the effective visibility are then given by
\begin{equation}
\Rpair(\Tw)=\frac{2N_{\mathrm{ref}}(\Tw)}{\Tatt},\qquad
\Vbar(\Tw)=\frac{N_{\mathrm{int}}(\Tw)}{N_{\mathrm{ref}}(\Tw)},
\label{eq:rate}
\end{equation}
where the factor of two comes from the 50:50 splitting factor. The pair probability per attempt is $\Rpair\Tatt$, 0.05--0.50 for the designs here. We assume uninterrupted attempts; a fixed overhead $T_s$ after each heralded pair, for example to use the entanglement, lowers the rate to $\Rpair/(1+\Rpair T_s)$; both pair probability per attempt and rate with fixed overhead are monotonic in $\Rpair$. The effective visibility $\Vbar$ is the window-integrated Hong--Ou--Mandel visibility with each pair weighted by the probability that neither node leaves a which-path record, and reduces to the true Hong--Ou--Mandel visibility for $q_i=0$ and $s_i=1$. Narrower windows improve the visibility by selecting photons with similar arrival times, at the cost of reduced pair rates as more photons are excluded. The visibility at finite windows is limited by the variation in decay rate across possible atomic positions. The maximum visibility at vanishing pair rate ($\Tw\rightarrow 0$) is limited by $q$ and $s$.

\begin{table*}[t]
\caption{\label{tab:designs}\textbf{Hand-Tuned and Optimized Cavities}$^{a}$}
\centering
\setlength{\tabcolsep}{3pt}
\begin{tabular}{l*{12}{c}}
\toprule
 & \multicolumn{2}{c}{$\Vbar\geq0.99$} & \multicolumn{2}{c}{$\Vbar\geq0.97$} & \multicolumn{2}{c}{$\Vbar\geq0.95$} & \multicolumn{2}{c}{$R_0=10^{4}$} & \multicolumn{2}{c}{$R_0=5\times10^{4}$} & \multicolumn{2}{c}{$R_0=10^{5}$} \\
\cmidrule(lr){2-3}\cmidrule(lr){4-5}\cmidrule(lr){6-7}\cmidrule(lr){8-9}\cmidrule(lr){10-11}\cmidrule(lr){12-13}
 & $n=8$ & A & $n=5$ & B & $n=4$ & C & $n=9$ & D & $n=5$ & E & $n=2$ & F \\
\midrule
loaded $Q$ & 1\,572 & 1\,215 & 5\,340 & 3\,928 & 8\,274 & 6\,294 & 1\,090 & 662 & 5\,340 & 3\,431 & 20\,331 & 15\,682 \\
$\beta$ & 0.971 & 0.989 & 0.971 & 0.992 & 0.971 & 0.994 & 0.971 & 0.986 & 0.971 & 0.992 & 0.968 & 0.995 \\
$\langle C\rangle$ & 1.19 & 1.30 & 4.06 & 3.81 & 6.29 & 5.64 & 0.82 & 0.67 & 4.06 & 3.40 & 15.48 & 9.35 \\
$\sigma_C/\langle C\rangle$ & 0.80 & 0.69 & 0.80 & 0.70 & 0.80 & 0.70 & 0.80 & 0.69 & 0.80 & 0.69 & 0.80 & 0.74 \\
$\langle\eta\rangle$ & 0.431 & 0.473 & 0.649 & 0.674 & 0.711 & 0.735 & 0.361 & 0.339 & 0.649 & 0.656 & 0.807 & 0.793 \\
$\langle q\rangle$ (\%) & 0.26 & 0.26 & 0.59 & 0.54 & 0.82 & 0.73 & 0.21 & 0.19 & 0.59 & 0.50 & 1.73 & 1.11 \\
$\langle 1-s\rangle$ (\%) & 0.06 & 0.06 & 0.09 & 0.09 & 0.11 & 0.11 & 0.06 & 0.06 & 0.09 & 0.09 & 0.18 & 0.13 \\
\midrule
$R$ at $\Vbar\geq0.99$ & \textbf{15.0} & \textbf{20.1} & 0 & 0 & 0 & 0 & 13.7 & 15.7 & 0 & 0 & 0 & 0 \\
$R$ at $\Vbar\geq0.97$ & 30.0 & 38.0 & \textbf{41.6} & \textbf{52.3} & 36.2 & 49.6 & 22.3 & 19.4 & 41.6 & 52.4 & 0 & 22.2 \\
$R$ at $\Vbar\geq0.95$ & 32.5 & 39.5 & 55.9 & 66.8 & \textbf{56.4} & \textbf{69.6} & 22.3 & 19.4 & 55.9 & 65.6 & 31.5 & 60.7 \\
$\Vbar$ at $R=10^{4}$~s$^{-1}$ & 0.9920 & 0.9926 & 0.9843 & 0.9859 & 0.9782 & 0.9811 & \textbf{0.9924} & \textbf{0.9936} & 0.9843 & 0.9871 & 0.9553 & 0.9714 \\
$\Vbar$ at $R=5\times10^{4}$~s$^{-1}$ & -- & -- & 0.9600 & 0.9720 & 0.9583 & 0.9697 & -- & -- & \textbf{0.9600} & \textbf{0.9723} & 0.9363 & 0.9590 \\
$\Vbar$ at $R=10^{5}$~s$^{-1}$ & -- & -- & -- & -- & -- & -- & -- & -- & -- & -- & \textbf{0.7815} & \textbf{0.8590} \\
$\Tw$ at the target (ns) & 6.0 & 6.8 & 4.5 & 6.0 & 4.6 & 6.3 & 6.6 & 8.6 & 6.4 & 6.5 & 18.9 & 13.2 \\
\bottomrule
\end{tabular}
\par\vspace{3pt}
\begin{minipage}{\textwidth}
\footnotesize $^{a}$Bold entries mark the target of each pair. Brackets denote thermal averages, weighted by detected photons for $q$ and $1-s$. $R$ is in units of $10^{3}$~s$^{-1}$; ``--'' indicates that no window up to 30~ns reaches the rate.
\end{minipage}
\end{table*}

\subsection{Design Objective}

For designs A--C, we maximize the pair rate subject to a visibility threshold $\Vth$. Because $\Rpair$ grows monotonically with the window while visibility decreases, the optimal window is the largest one which meets the visibility threshold. Our design objective is then
\begin{equation}
\begin{aligned}
R&=\max_{\Tw\leq30~\mathrm{ns}}\bigl\{\Rpair(\Tw):\Vbar(\Tw)\geq\Vth\bigr\}=\Rpair(\Tw^{*}),\\
\Tw^{*}&=\max\{\Tw\leq30~\mathrm{ns}:\Vbar(\Tw)\geq\Vth\},
\end{aligned}
\label{eq:objectiveMaxRate}
\end{equation}
with $\Vth=0.99$, 0.97, and 0.95 for designs A, B, and C, respectively, and $R=0$ if no window qualifies. For designs D--F, we instead maximize the visibility subject to a fixed target rate:
\begin{equation}
\begin{aligned} 
\Vbar_{R}&=\max_{\Tw\leq30~\mathrm{ns}}\bigl\{\Vbar(\Tw):\Rpair(\Tw)\geq R_0\bigr\}=\Vbar(T_r^{*}),\\
T_r^{*}&=\min\{\Tw\leq30~\mathrm{ns}:\Rpair(\Tw)\geq R_0\},
\end{aligned}
\label{eq:objectiveMaxVis}
\end{equation}
with $R_0=10^{4}$, $5\times10^{4}$, and $10^{5}$~s$^{-1}$ for designs D, E, and F, respectively. $\Vbar$ is the figure of merit for links that herald entanglement by two-photon interference. The fidelity of a given protocol also depends on its timing and operations, which are outside the scope of this work; Supplement 1, Section S6 gives an example. 

\section{Results}

\subsection{Hand-Tuned Baseline}
\label{sec:hand}

To hand-tune the cavities, we use a reduced analytic model of the emission (Supplement 1, Section S4), which suggests an over-coupled conventional cavity with target-dependent cooperativity is optimal. As a baseline, we take a conventional cavity with 66 periods of 149-nm circular holes and a tapered lattice constant about the defect and output mirror, remove $n=1$--11 periods from the output end of its front mirror, and leave the rest unchanged. As $n$ grows, $\langle C\rangle$ falls from 24 to 0.4, whereas $\beta$ stays near 0.97. For each target, we use the cut that performs best at that target as the hand-tuned baseline: $n=8$ for A, $n=9$ for D, $n=5$ for B and E, $n=4$ for C, and $n=2$ for F (Table~\ref{tab:designs}). 

\subsection{Optimization Procedure}

We take the hand-tuned baseline as the initial point for optimization of each target, except D and F, which start from the $n=8$ and $n=3$ cuts (this is not necessary at most targets; similar performance is obtained using the same 66-period cavity as the initialization for all design targets, see Supplement 1, Section S8). The $n=8$ cut comes within 6\% of the baseline of D in $1-\Vbar$, and $n=3$ has the mean cooperativity closest to that of F but reaches at most $9.7\times10^{4}$~s$^{-1}$. We optimize the lattice constant and the two hole axes of each cell, as well as the beam-width profile, subject to an 80-nm minimum feature size enforced throughout optimization, comparable to the smallest features of suspended SiN nanophotonic devices~\cite{khan2011,yu2014,grutter2015}. At each iteration, the objective and its adjoint gradient are obtained from cavity and tweezer simulations, which take approximately 5 minutes on one NVIDIA B200 GPU. We run six optimizations until convergence, three at fixed visibility target [Fig.~\ref{fig:designs}(b)] and three at fixed rate target [Fig.~\ref{fig:fixedrate}(b)].

\subsection{Fix Visibility, Maximize Rate}

The inverse design results for the fixed visibility designs can be seen in Fig.~\ref{fig:designs}(c). Design A reaches $2.01\times10^{4}$ pairs~s$^{-1}$ at $\Vbar\geq0.99$, B reaches $5.23\times10^{4}$~s$^{-1}$ at 0.97, and C reaches $6.96\times10^{4}$~s$^{-1}$ at 0.95 (Table~\ref{tab:designs}). All outperform their hand-tuned starting points, by 34\%, 26\%, and 23\%, respectively, and they are locally optimal relative to each other: at each visibility target, inverse design finds unique geometries that optimize the performance for that specific target, different from the optimal geometry at other visibilities.

The improvement was achieved primarily by reducing the spread of the cooperativity $C$ over the thermal cloud, with a smaller contribution from raising the waveguide fraction $\beta$ (Supplement 1, Section S4). Designs A--C have waveguide fractions of 0.989--0.994, compared with 0.97 for their starts (Table~\ref{tab:designs}). Their mean cooperativities stay close to those of their starts, with larger cooperativity optimal for lower visibility targets. A lower cooperativity causes the atom to decay more slowly during the pulse, reducing double-excitation errors. Second, less light is scattered from the other qubit state; $\langle 1-s\rangle$ rises from 0.06\% for A to 0.11\% for C. The relative spread of the cooperativity over the cloud, $\sigma_C/\langle C\rangle$, falls from 0.80 for the starts to 0.69--0.70 for A--C, mainly because $C$ decays over 83--90~nm above the designs, instead of 68~nm in the hand-tuned starts. This demonstrates that raising collection efficiency alone is not optimal for creating higher-fidelity entanglement links. 

After ideal thermal tuning back onto the D2 line~\cite{tiecke2014,samutpraphoot2020}, an over- or underetch of $\pm2$~nm lowers the rate of the designs by at most 3.3\% (Supplement 1, Section S5). The gains also persist under intrinsic cavity loss, static trap offsets, and random disorder of the holes, and the designs are less sensitive to disorder than the hand-tuned cuts (Supplement 1, Section S9).

\subsection{Fix Rate, Maximize Visibility} 

The inverse design results for the fixed rate designs can be seen in Fig.~\ref{fig:fixedrate}(c). With $R_0=10^{4}$, $5\times10^{4}$, and $10^{5}$~s$^{-1}$ for designs D, E, and F, respectively, the designs achieve visibilities of $\Vbar=0.9936$, 0.9723, and 0.8590, respectively. This can be compared with $\Vbar=0.9924$, 0.9600, and 0.7815 for their hand-tuned baselines (Table~\ref{tab:designs} and Fig.~\ref{fig:fixedrate}), so that the designs lower $1-\Vbar$ by 15\%, 31\%, and 35\%, respectively. As with the fixed visibility designs, each fixed rate design performs better at its target operating point than any other design. The fixed rate objective leads to nearly the same trade-off as the fixed visibility objective [Figs.~\ref{fig:designs}(c) and \ref{fig:fixedrate}(c)]. An over- or underetch of $\pm2$~nm lowers the visibility of these designs by at most 0.015 (Supplement 1, Section S5).

\section{Discussion}

We inverse-designed SiN nanobeam cavities for $^{87}$Rb using Hong--Ou--Mandel visibility and pair production rate as a high-level design objective naturally incorporating the cavity, the tweezer trap, the thermal cloud, and the emission dynamics of the atom, without summing competing physical figures of merit in the objective function with arbitrary weights. Removing mirror periods from a conventional cavity, as suggested by a reduced analytic model, reaches a low cooperativity and good visibility and rate, but inverse design additionally raises $\beta$ to about 0.99 and narrows the spread of $C$. The inverse designs exceed the pair rates of their starts by 23\%--34\% at visibility thresholds of 0.99, 0.97, and 0.95, and at fixed pair rates up to $10^{5}$~s$^{-1}$, they lower $1-\Vbar$ by 15\%--35\%. All designs satisfy an 80-nm minimum feature size, and after ideal thermal tuning, an etch bias of $\pm2$~nm changes their rates by at most 3.3\% and their visibilities by at most 0.015. Because each target gives a different optimum, we conclude that the objective should be set by the actual requirements of the link, with inverse design a natural choice to find geometries which best realize a given design objective.

Our results rely on a number of assumptions. We use ideal detectors without timing jitter and a waveguide-to-fiber efficiency of 0.97, we neglect atom--surface forces (predicted to move the trap by less than 2~nm, see Supplement 1, Section S9), photon recoil, and the differential light shift of the trap (which can be avoided by switching the trap off during emission). We assume the cavity is resonant with the atom and neglect magnetic-field and other MHz-level frequency noise, which matter because the photons are only $\sim$10--60~MHz wide. We take an atom temperature of 100~$\mu$K, a conservative choice: tweezer-trapped atoms are routinely cooled to 10--20~$\mu$K in free space, and at 15~$\mu$K the pair rates of designs A--C are 1.8--2.8 times higher (Supplement 1, Section S9). In practice, however, cooling to such temperatures within a few hundred nanometers of a chip surface remains a challenge. We evaluate the etch tolerance after ideal thermal tuning.  The reported pair rate characterizes the source under a visibility constraint, whereas a complete entanglement rate also depends on the heralding protocol and on experimental losses. A two-click link, for example, heralds at half the pair rate, $1.0\times10^{4}$~s$^{-1}$ for design A, with an average collection efficiency of 0.47 per node, compared with $\sim$1\% for a free-space objective~\cite{vanleent2022} (Supplement 1, Section S6). Our figure of merit assumes a protocol that heralds entanglement by two-photon interference, which requires only that the detectors cannot tell which atom emitted each photon; time-resolved detection tolerates differences in photon shape at the cost of rate, which is the trade-off optimized here. Other approaches, such as transferring a photon from one node to another or reflecting it from a second cavity~\cite{cirac1997,ritter2012,daiss2021,knaut2024}, instead require mode matching to the receiving node and would call for a different objective. At 780~nm, a fiber loss of $\approx$4~dB/km~\cite{covey2023} restricts such links to local connections, for example between arrays in one building, and longer links require conversion to telecom wavelengths~\cite{vanleent2022}.

Further gains could be realized by using entanglement rate itself as the design objective, at the cost of restricting the results to a specific protocol. Expanding the design space to include arbitrary topologies beyond 1D photonic crystals could likewise reach higher performance, at the cost of more complex fabricability checks. These results position inverse design as an important tool in maximizing the performance of high-rate, high-fidelity entanglement links between atom arrays.

\vspace{6pt}

\noindent\textbf{Disclosures.} The authors declare no conflicts of interest.

\noindent\textbf{Acknowledgments.} EYM acknowledges the support of Georgia Lee Chair in Physics from UC Berkeley.

\noindent\textbf{Data availability.} Data underlying the results presented in this paper, including the design files, optimization logs, and simulated fields, are available in Ref.~\cite{atomcavitylink2026}, together with the optimization and analysis code. The FDTD solver fdtdx is open source~\cite{mahlau2026}.

\noindent\textbf{Supplemental document.} See Supplement 1 for supporting content.

\bibliographystyle{apsrev4-2}
\bibliography{references}

%apsrev4-2.bst 2019-01-14 (MD) hand-edited version of apsrev4-1.bst
%Control: key (0)
%Control: author (72) initials jnrlst
%Control: editor formatted (1) identically to author
%Control: production of article title (-1) disabled
%Control: page (0) single
%Control: year (1) truncated
%Control: production of eprint (0) enabled
\begin{thebibliography}{60}%
\makeatletter
\providecommand \@ifxundefined [1]{%
 \@ifx{#1\undefined}
}%
\providecommand \@ifnum [1]{%
 \ifnum #1\expandafter \@firstoftwo
 \else \expandafter \@secondoftwo
 \fi
}%
\providecommand \@ifx [1]{%
 \ifx #1\expandafter \@firstoftwo
 \else \expandafter \@secondoftwo
 \fi
}%
\providecommand \natexlab [1]{#1}%
\providecommand \enquote  [1]{``#1''}%
\providecommand \bibnamefont  [1]{#1}%
\providecommand \bibfnamefont [1]{#1}%
\providecommand \citenamefont [1]{#1}%
\providecommand \href@noop [0]{\@secondoftwo}%
\providecommand \href [0]{\begingroup \@sanitize@url \@href}%
\providecommand \@href[1]{\@@startlink{#1}\@@href}%
\providecommand \@@href[1]{\endgroup#1\@@endlink}%
\providecommand \@sanitize@url [0]{\catcode `\\12\catcode `\$12\catcode
  `\&12\catcode `\#12\catcode `\^12\catcode `\_12\catcode `\%12\relax}%
\providecommand \@@startlink[1]{}%
\providecommand \@@endlink[0]{}%
\providecommand \url  [0]{\begingroup\@sanitize@url \@url }%
\providecommand \@url [1]{\endgroup\@href {#1}{\urlprefix }}%
\providecommand \urlprefix  [0]{URL }%
\providecommand \Eprint [0]{\href }%
\providecommand \doibase [0]{https://doi.org/}%
\providecommand \selectlanguage [0]{\@gobble}%
\providecommand \bibinfo  [0]{\@secondoftwo}%
\providecommand \bibfield  [0]{\@secondoftwo}%
\providecommand \translation [1]{[#1]}%
\providecommand \BibitemOpen [0]{}%
\providecommand \bibitemStop [0]{}%
\providecommand \bibitemNoStop [0]{.\EOS\space}%
\providecommand \EOS [0]{\spacefactor3000\relax}%
\providecommand \BibitemShut  [1]{\csname bibitem#1\endcsname}%
\let\auto@bib@innerbib\@empty
%</preamble>
\bibitem [{\citenamefont {Saffman}\ \emph {et~al.}(2010)\citenamefont
  {Saffman}, \citenamefont {Walker},\ and\ \citenamefont
  {M{\o}lmer}}]{saffman2010}%
  \BibitemOpen
  \bibfield  {author} {\bibinfo {author} {\bibfnamefont {M.}~\bibnamefont
  {Saffman}}, \bibinfo {author} {\bibfnamefont {T.~G.}\ \bibnamefont
  {Walker}},\ and\ \bibinfo {author} {\bibfnamefont {K.}~\bibnamefont
  {M{\o}lmer}},\ }\href@noop {} {\bibfield  {journal} {\bibinfo  {journal}
  {Reviews of Modern Physics}\ }\textbf {\bibinfo {volume} {82}},\ \bibinfo
  {pages} {2313} (\bibinfo {year} {2010})}\BibitemShut {NoStop}%
\bibitem [{\citenamefont {Ebadi}\ \emph {et~al.}(2021)\citenamefont {Ebadi},
  \citenamefont {Wang}, \citenamefont {Levine}, \citenamefont {Keesling},
  \citenamefont {Semeghini}, \citenamefont {Omran}, \citenamefont {Bluvstein},
  \citenamefont {Samajdar}, \citenamefont {Pichler}, \citenamefont {Ho},
  \citenamefont {Choi}, \citenamefont {Sachdev}, \citenamefont {Greiner},
  \citenamefont {Vuleti{\'c}},\ and\ \citenamefont {Lukin}}]{ebadi2021}%
  \BibitemOpen
  \bibfield  {author} {\bibinfo {author} {\bibfnamefont {S.}~\bibnamefont
  {Ebadi}}, \bibinfo {author} {\bibfnamefont {T.~T.}\ \bibnamefont {Wang}},
  \bibinfo {author} {\bibfnamefont {H.}~\bibnamefont {Levine}}, \bibinfo
  {author} {\bibfnamefont {A.}~\bibnamefont {Keesling}}, \bibinfo {author}
  {\bibfnamefont {G.}~\bibnamefont {Semeghini}}, \bibinfo {author}
  {\bibfnamefont {A.}~\bibnamefont {Omran}}, \bibinfo {author} {\bibfnamefont
  {D.}~\bibnamefont {Bluvstein}}, \bibinfo {author} {\bibfnamefont
  {R.}~\bibnamefont {Samajdar}}, \bibinfo {author} {\bibfnamefont
  {H.}~\bibnamefont {Pichler}}, \bibinfo {author} {\bibfnamefont {W.~W.}\
  \bibnamefont {Ho}}, \bibinfo {author} {\bibfnamefont {S.}~\bibnamefont
  {Choi}}, \bibinfo {author} {\bibfnamefont {S.}~\bibnamefont {Sachdev}},
  \bibinfo {author} {\bibfnamefont {M.}~\bibnamefont {Greiner}}, \bibinfo
  {author} {\bibfnamefont {V.}~\bibnamefont {Vuleti{\'c}}},\ and\ \bibinfo
  {author} {\bibfnamefont {M.~D.}\ \bibnamefont {Lukin}},\ }\href@noop {}
  {\bibfield  {journal} {\bibinfo  {journal} {Nature}\ }\textbf {\bibinfo
  {volume} {595}},\ \bibinfo {pages} {227} (\bibinfo {year}
  {2021})}\BibitemShut {NoStop}%
\bibitem [{\citenamefont {Evered}\ \emph {et~al.}(2023)\citenamefont {Evered},
  \citenamefont {Bluvstein}, \citenamefont {Kalinowski}, \citenamefont {Ebadi},
  \citenamefont {Manovitz}, \citenamefont {Zhou}, \citenamefont {Li},
  \citenamefont {Geim}, \citenamefont {Wang}, \citenamefont {Maskara},
  \citenamefont {Levine}, \citenamefont {Semeghini}, \citenamefont {Greiner},
  \citenamefont {Vuleti{\'c}},\ and\ \citenamefont {Lukin}}]{evered2023}%
  \BibitemOpen
  \bibfield  {author} {\bibinfo {author} {\bibfnamefont {S.~J.}\ \bibnamefont
  {Evered}}, \bibinfo {author} {\bibfnamefont {D.}~\bibnamefont {Bluvstein}},
  \bibinfo {author} {\bibfnamefont {M.}~\bibnamefont {Kalinowski}}, \bibinfo
  {author} {\bibfnamefont {S.}~\bibnamefont {Ebadi}}, \bibinfo {author}
  {\bibfnamefont {T.}~\bibnamefont {Manovitz}}, \bibinfo {author}
  {\bibfnamefont {H.}~\bibnamefont {Zhou}}, \bibinfo {author} {\bibfnamefont
  {S.~H.}\ \bibnamefont {Li}}, \bibinfo {author} {\bibfnamefont {A.~A.}\
  \bibnamefont {Geim}}, \bibinfo {author} {\bibfnamefont {T.~T.}\ \bibnamefont
  {Wang}}, \bibinfo {author} {\bibfnamefont {N.}~\bibnamefont {Maskara}},
  \bibinfo {author} {\bibfnamefont {H.}~\bibnamefont {Levine}}, \bibinfo
  {author} {\bibfnamefont {G.}~\bibnamefont {Semeghini}}, \bibinfo {author}
  {\bibfnamefont {M.}~\bibnamefont {Greiner}}, \bibinfo {author} {\bibfnamefont
  {V.}~\bibnamefont {Vuleti{\'c}}},\ and\ \bibinfo {author} {\bibfnamefont
  {M.~D.}\ \bibnamefont {Lukin}},\ }\href@noop {} {\bibfield  {journal}
  {\bibinfo  {journal} {Nature}\ }\textbf {\bibinfo {volume} {622}},\ \bibinfo
  {pages} {268} (\bibinfo {year} {2023})}\BibitemShut {NoStop}%
\bibitem [{\citenamefont {Bluvstein}\ \emph {et~al.}(2024)\citenamefont
  {Bluvstein}, \citenamefont {Evered}, \citenamefont {Geim}, \citenamefont
  {Li}, \citenamefont {Zhou}, \citenamefont {Manovitz}, \citenamefont {Ebadi},
  \citenamefont {Cain}, \citenamefont {Kalinowski}, \citenamefont {Hangleiter}
  \emph {et~al.}}]{bluvstein2024}%
  \BibitemOpen
  \bibfield  {author} {\bibinfo {author} {\bibfnamefont {D.}~\bibnamefont
  {Bluvstein}}, \bibinfo {author} {\bibfnamefont {S.~J.}\ \bibnamefont
  {Evered}}, \bibinfo {author} {\bibfnamefont {A.~A.}\ \bibnamefont {Geim}},
  \bibinfo {author} {\bibfnamefont {S.~H.}\ \bibnamefont {Li}}, \bibinfo
  {author} {\bibfnamefont {H.}~\bibnamefont {Zhou}}, \bibinfo {author}
  {\bibfnamefont {T.}~\bibnamefont {Manovitz}}, \bibinfo {author}
  {\bibfnamefont {S.}~\bibnamefont {Ebadi}}, \bibinfo {author} {\bibfnamefont
  {M.}~\bibnamefont {Cain}}, \bibinfo {author} {\bibfnamefont {M.}~\bibnamefont
  {Kalinowski}}, \bibinfo {author} {\bibfnamefont {D.}~\bibnamefont
  {Hangleiter}}, \emph {et~al.},\ }\href@noop {} {\bibfield  {journal}
  {\bibinfo  {journal} {Nature}\ }\textbf {\bibinfo {volume} {626}},\ \bibinfo
  {pages} {58} (\bibinfo {year} {2024})}\BibitemShut {NoStop}%
\bibitem [{\citenamefont {Kimble}(2008)}]{kimble2008}%
  \BibitemOpen
  \bibfield  {author} {\bibinfo {author} {\bibfnamefont {H.~J.}\ \bibnamefont
  {Kimble}},\ }\href@noop {} {\bibfield  {journal} {\bibinfo  {journal}
  {Nature}\ }\textbf {\bibinfo {volume} {453}},\ \bibinfo {pages} {1023}
  (\bibinfo {year} {2008})}\BibitemShut {NoStop}%
\bibitem [{\citenamefont {Duan}\ and\ \citenamefont {Monroe}(2010)}]{duan2010}%
  \BibitemOpen
  \bibfield  {author} {\bibinfo {author} {\bibfnamefont {L.-M.}\ \bibnamefont
  {Duan}}\ and\ \bibinfo {author} {\bibfnamefont {C.}~\bibnamefont {Monroe}},\
  }\href@noop {} {\bibfield  {journal} {\bibinfo  {journal} {Reviews of Modern
  Physics}\ }\textbf {\bibinfo {volume} {82}},\ \bibinfo {pages} {1209}
  (\bibinfo {year} {2010})}\BibitemShut {NoStop}%
\bibitem [{\citenamefont {Monroe}\ \emph {et~al.}(2014)\citenamefont {Monroe},
  \citenamefont {Raussendorf}, \citenamefont {Ruthven}, \citenamefont {Brown},
  \citenamefont {Maunz}, \citenamefont {Duan},\ and\ \citenamefont
  {Kim}}]{monroe2014}%
  \BibitemOpen
  \bibfield  {author} {\bibinfo {author} {\bibfnamefont {C.}~\bibnamefont
  {Monroe}}, \bibinfo {author} {\bibfnamefont {R.}~\bibnamefont {Raussendorf}},
  \bibinfo {author} {\bibfnamefont {A.}~\bibnamefont {Ruthven}}, \bibinfo
  {author} {\bibfnamefont {K.~R.}\ \bibnamefont {Brown}}, \bibinfo {author}
  {\bibfnamefont {P.}~\bibnamefont {Maunz}}, \bibinfo {author} {\bibfnamefont
  {L.-M.}\ \bibnamefont {Duan}},\ and\ \bibinfo {author} {\bibfnamefont
  {J.}~\bibnamefont {Kim}},\ }\href@noop {} {\bibfield  {journal} {\bibinfo
  {journal} {Physical Review A}\ }\textbf {\bibinfo {volume} {89}},\ \bibinfo
  {pages} {022317} (\bibinfo {year} {2014})}\BibitemShut {NoStop}%
\bibitem [{\citenamefont {Wehner}\ \emph {et~al.}(2018)\citenamefont {Wehner},
  \citenamefont {Elkouss},\ and\ \citenamefont {Hanson}}]{wehner2018}%
  \BibitemOpen
  \bibfield  {author} {\bibinfo {author} {\bibfnamefont {S.}~\bibnamefont
  {Wehner}}, \bibinfo {author} {\bibfnamefont {D.}~\bibnamefont {Elkouss}},\
  and\ \bibinfo {author} {\bibfnamefont {R.}~\bibnamefont {Hanson}},\
  }\href@noop {} {\bibfield  {journal} {\bibinfo  {journal} {Science}\ }\textbf
  {\bibinfo {volume} {362}},\ \bibinfo {pages} {eaam9288} (\bibinfo {year}
  {2018})}\BibitemShut {NoStop}%
\bibitem [{\citenamefont {Covey}\ \emph {et~al.}(2023)\citenamefont {Covey},
  \citenamefont {Weinfurter},\ and\ \citenamefont {Bernien}}]{covey2023}%
  \BibitemOpen
  \bibfield  {author} {\bibinfo {author} {\bibfnamefont {J.~P.}\ \bibnamefont
  {Covey}}, \bibinfo {author} {\bibfnamefont {H.}~\bibnamefont {Weinfurter}},\
  and\ \bibinfo {author} {\bibfnamefont {H.}~\bibnamefont {Bernien}},\
  }\href@noop {} {\bibfield  {journal} {\bibinfo  {journal} {npj Quantum
  Information}\ }\textbf {\bibinfo {volume} {9}},\ \bibinfo {pages} {90}
  (\bibinfo {year} {2023})}\BibitemShut {NoStop}%
\bibitem [{\citenamefont {Barrett}\ and\ \citenamefont
  {Kok}(2005)}]{barrett2005}%
  \BibitemOpen
  \bibfield  {author} {\bibinfo {author} {\bibfnamefont {S.~D.}\ \bibnamefont
  {Barrett}}\ and\ \bibinfo {author} {\bibfnamefont {P.}~\bibnamefont {Kok}},\
  }\href@noop {} {\bibfield  {journal} {\bibinfo  {journal} {Physical Review
  A}\ }\textbf {\bibinfo {volume} {71}},\ \bibinfo {pages} {060310} (\bibinfo
  {year} {2005})}\BibitemShut {NoStop}%
\bibitem [{\citenamefont {Hofmann}\ \emph {et~al.}(2012)\citenamefont
  {Hofmann}, \citenamefont {Krug}, \citenamefont {Ortegel}, \citenamefont
  {G{\'e}rard}, \citenamefont {Weber}, \citenamefont {Rosenfeld},\ and\
  \citenamefont {Weinfurter}}]{hofmann2012}%
  \BibitemOpen
  \bibfield  {author} {\bibinfo {author} {\bibfnamefont {J.}~\bibnamefont
  {Hofmann}}, \bibinfo {author} {\bibfnamefont {M.}~\bibnamefont {Krug}},
  \bibinfo {author} {\bibfnamefont {N.}~\bibnamefont {Ortegel}}, \bibinfo
  {author} {\bibfnamefont {L.}~\bibnamefont {G{\'e}rard}}, \bibinfo {author}
  {\bibfnamefont {M.}~\bibnamefont {Weber}}, \bibinfo {author} {\bibfnamefont
  {W.}~\bibnamefont {Rosenfeld}},\ and\ \bibinfo {author} {\bibfnamefont
  {H.}~\bibnamefont {Weinfurter}},\ }\href@noop {} {\bibfield  {journal}
  {\bibinfo  {journal} {Science}\ }\textbf {\bibinfo {volume} {337}},\ \bibinfo
  {pages} {72} (\bibinfo {year} {2012})}\BibitemShut {NoStop}%
\bibitem [{\citenamefont {Rosenfeld}\ \emph {et~al.}(2017)\citenamefont
  {Rosenfeld}, \citenamefont {Burchardt}, \citenamefont {Garthoff},
  \citenamefont {Redeker}, \citenamefont {Ortegel}, \citenamefont {Rau},\ and\
  \citenamefont {Weinfurter}}]{rosenfeld2017}%
  \BibitemOpen
  \bibfield  {author} {\bibinfo {author} {\bibfnamefont {W.}~\bibnamefont
  {Rosenfeld}}, \bibinfo {author} {\bibfnamefont {D.}~\bibnamefont
  {Burchardt}}, \bibinfo {author} {\bibfnamefont {R.}~\bibnamefont {Garthoff}},
  \bibinfo {author} {\bibfnamefont {K.}~\bibnamefont {Redeker}}, \bibinfo
  {author} {\bibfnamefont {N.}~\bibnamefont {Ortegel}}, \bibinfo {author}
  {\bibfnamefont {M.}~\bibnamefont {Rau}},\ and\ \bibinfo {author}
  {\bibfnamefont {H.}~\bibnamefont {Weinfurter}},\ }\href@noop {} {\bibfield
  {journal} {\bibinfo  {journal} {Physical Review Letters}\ }\textbf {\bibinfo
  {volume} {119}},\ \bibinfo {pages} {010402} (\bibinfo {year}
  {2017})}\BibitemShut {NoStop}%
\bibitem [{\citenamefont {Stephenson}\ \emph {et~al.}(2020)\citenamefont
  {Stephenson}, \citenamefont {Nadlinger}, \citenamefont {Nichol},
  \citenamefont {An}, \citenamefont {Drmota}, \citenamefont {Ballance},
  \citenamefont {Thirumalai}, \citenamefont {Goodwin}, \citenamefont {Lucas},\
  and\ \citenamefont {Ballance}}]{stephenson2020}%
  \BibitemOpen
  \bibfield  {author} {\bibinfo {author} {\bibfnamefont {L.~J.}\ \bibnamefont
  {Stephenson}}, \bibinfo {author} {\bibfnamefont {D.~P.}\ \bibnamefont
  {Nadlinger}}, \bibinfo {author} {\bibfnamefont {B.~C.}\ \bibnamefont
  {Nichol}}, \bibinfo {author} {\bibfnamefont {S.}~\bibnamefont {An}}, \bibinfo
  {author} {\bibfnamefont {P.}~\bibnamefont {Drmota}}, \bibinfo {author}
  {\bibfnamefont {T.~G.}\ \bibnamefont {Ballance}}, \bibinfo {author}
  {\bibfnamefont {K.}~\bibnamefont {Thirumalai}}, \bibinfo {author}
  {\bibfnamefont {J.~F.}\ \bibnamefont {Goodwin}}, \bibinfo {author}
  {\bibfnamefont {D.~M.}\ \bibnamefont {Lucas}},\ and\ \bibinfo {author}
  {\bibfnamefont {C.~J.}\ \bibnamefont {Ballance}},\ }\href@noop {} {\bibfield
  {journal} {\bibinfo  {journal} {Physical Review Letters}\ }\textbf {\bibinfo
  {volume} {124}},\ \bibinfo {pages} {110501} (\bibinfo {year}
  {2020})}\BibitemShut {NoStop}%
\bibitem [{\citenamefont {van Leent}\ \emph {et~al.}(2022)\citenamefont {van
  Leent}, \citenamefont {Bock}, \citenamefont {Fertig}, \citenamefont
  {Garthoff}, \citenamefont {Eppelt}, \citenamefont {Zhou}, \citenamefont
  {Malik}, \citenamefont {Seubert}, \citenamefont {Bauer}, \citenamefont
  {Rosenfeld}, \citenamefont {Zhang}, \citenamefont {Becher},\ and\
  \citenamefont {Weinfurter}}]{vanleent2022}%
  \BibitemOpen
  \bibfield  {author} {\bibinfo {author} {\bibfnamefont {T.}~\bibnamefont {van
  Leent}}, \bibinfo {author} {\bibfnamefont {M.}~\bibnamefont {Bock}}, \bibinfo
  {author} {\bibfnamefont {F.}~\bibnamefont {Fertig}}, \bibinfo {author}
  {\bibfnamefont {R.}~\bibnamefont {Garthoff}}, \bibinfo {author}
  {\bibfnamefont {S.}~\bibnamefont {Eppelt}}, \bibinfo {author} {\bibfnamefont
  {Y.}~\bibnamefont {Zhou}}, \bibinfo {author} {\bibfnamefont {P.}~\bibnamefont
  {Malik}}, \bibinfo {author} {\bibfnamefont {M.}~\bibnamefont {Seubert}},
  \bibinfo {author} {\bibfnamefont {T.}~\bibnamefont {Bauer}}, \bibinfo
  {author} {\bibfnamefont {W.}~\bibnamefont {Rosenfeld}}, \bibinfo {author}
  {\bibfnamefont {W.}~\bibnamefont {Zhang}}, \bibinfo {author} {\bibfnamefont
  {C.}~\bibnamefont {Becher}},\ and\ \bibinfo {author} {\bibfnamefont
  {H.}~\bibnamefont {Weinfurter}},\ }\href@noop {} {\bibfield  {journal}
  {\bibinfo  {journal} {Nature}\ }\textbf {\bibinfo {volume} {607}},\ \bibinfo
  {pages} {69} (\bibinfo {year} {2022})}\BibitemShut {NoStop}%
\bibitem [{\citenamefont {Bernien}\ \emph {et~al.}(2013)\citenamefont
  {Bernien}, \citenamefont {Hensen}, \citenamefont {Pfaff}, \citenamefont
  {Koolstra}, \citenamefont {Blok}, \citenamefont {Robledo}, \citenamefont
  {Taminiau}, \citenamefont {Markham}, \citenamefont {Twitchen}, \citenamefont
  {Childress},\ and\ \citenamefont {Hanson}}]{bernien2013}%
  \BibitemOpen
  \bibfield  {author} {\bibinfo {author} {\bibfnamefont {H.}~\bibnamefont
  {Bernien}}, \bibinfo {author} {\bibfnamefont {B.}~\bibnamefont {Hensen}},
  \bibinfo {author} {\bibfnamefont {W.}~\bibnamefont {Pfaff}}, \bibinfo
  {author} {\bibfnamefont {G.}~\bibnamefont {Koolstra}}, \bibinfo {author}
  {\bibfnamefont {M.~S.}\ \bibnamefont {Blok}}, \bibinfo {author}
  {\bibfnamefont {L.}~\bibnamefont {Robledo}}, \bibinfo {author} {\bibfnamefont
  {T.~H.}\ \bibnamefont {Taminiau}}, \bibinfo {author} {\bibfnamefont
  {M.}~\bibnamefont {Markham}}, \bibinfo {author} {\bibfnamefont {D.~J.}\
  \bibnamefont {Twitchen}}, \bibinfo {author} {\bibfnamefont {L.}~\bibnamefont
  {Childress}},\ and\ \bibinfo {author} {\bibfnamefont {R.}~\bibnamefont
  {Hanson}},\ }\href {https://doi.org/10.1038/nature12016} {\bibfield
  {journal} {\bibinfo  {journal} {Nature}\ }\textbf {\bibinfo {volume} {497}},\
  \bibinfo {pages} {86} (\bibinfo {year} {2013})}\BibitemShut {NoStop}%
\bibitem [{\citenamefont {Hensen}\ \emph {et~al.}(2015)\citenamefont {Hensen},
  \citenamefont {Bernien}, \citenamefont {Dr{\'e}au}, \citenamefont {Reiserer},
  \citenamefont {Kalb}, \citenamefont {Blok}, \citenamefont {Ruitenberg},
  \citenamefont {Vermeulen}, \citenamefont {Schouten}, \citenamefont
  {Abell{\'a}n}, \citenamefont {Amaya}, \citenamefont {Pruneri}, \citenamefont
  {Mitchell}, \citenamefont {Markham}, \citenamefont {Twitchen}, \citenamefont
  {Elkouss}, \citenamefont {Wehner}, \citenamefont {Taminiau},\ and\
  \citenamefont {Hanson}}]{hensen2015}%
  \BibitemOpen
  \bibfield  {author} {\bibinfo {author} {\bibfnamefont {B.}~\bibnamefont
  {Hensen}}, \bibinfo {author} {\bibfnamefont {H.}~\bibnamefont {Bernien}},
  \bibinfo {author} {\bibfnamefont {A.~E.}\ \bibnamefont {Dr{\'e}au}}, \bibinfo
  {author} {\bibfnamefont {A.}~\bibnamefont {Reiserer}}, \bibinfo {author}
  {\bibfnamefont {N.}~\bibnamefont {Kalb}}, \bibinfo {author} {\bibfnamefont
  {M.~S.}\ \bibnamefont {Blok}}, \bibinfo {author} {\bibfnamefont
  {J.}~\bibnamefont {Ruitenberg}}, \bibinfo {author} {\bibfnamefont {R.~F.~L.}\
  \bibnamefont {Vermeulen}}, \bibinfo {author} {\bibfnamefont {R.~N.}\
  \bibnamefont {Schouten}}, \bibinfo {author} {\bibfnamefont {C.}~\bibnamefont
  {Abell{\'a}n}}, \bibinfo {author} {\bibfnamefont {W.}~\bibnamefont {Amaya}},
  \bibinfo {author} {\bibfnamefont {V.}~\bibnamefont {Pruneri}}, \bibinfo
  {author} {\bibfnamefont {M.~W.}\ \bibnamefont {Mitchell}}, \bibinfo {author}
  {\bibfnamefont {M.}~\bibnamefont {Markham}}, \bibinfo {author} {\bibfnamefont
  {D.~J.}\ \bibnamefont {Twitchen}}, \bibinfo {author} {\bibfnamefont
  {D.}~\bibnamefont {Elkouss}}, \bibinfo {author} {\bibfnamefont
  {S.}~\bibnamefont {Wehner}}, \bibinfo {author} {\bibfnamefont {T.~H.}\
  \bibnamefont {Taminiau}},\ and\ \bibinfo {author} {\bibfnamefont
  {R.}~\bibnamefont {Hanson}},\ }\href {https://doi.org/10.1038/nature15759}
  {\bibfield  {journal} {\bibinfo  {journal} {Nature}\ }\textbf {\bibinfo
  {volume} {526}},\ \bibinfo {pages} {682} (\bibinfo {year}
  {2015})}\BibitemShut {NoStop}%
\bibitem [{\citenamefont {Knaut}\ \emph {et~al.}(2024)\citenamefont {Knaut},
  \citenamefont {Suleymanzade}, \citenamefont {Wei}, \citenamefont {Assumpcao},
  \citenamefont {Stas}, \citenamefont {Huan} \emph {et~al.}}]{knaut2024}%
  \BibitemOpen
  \bibfield  {author} {\bibinfo {author} {\bibfnamefont {C.~M.}\ \bibnamefont
  {Knaut}}, \bibinfo {author} {\bibfnamefont {A.}~\bibnamefont {Suleymanzade}},
  \bibinfo {author} {\bibfnamefont {Y.-C.}\ \bibnamefont {Wei}}, \bibinfo
  {author} {\bibfnamefont {D.~R.}\ \bibnamefont {Assumpcao}}, \bibinfo {author}
  {\bibfnamefont {P.-J.}\ \bibnamefont {Stas}}, \bibinfo {author}
  {\bibfnamefont {Y.~Q.}\ \bibnamefont {Huan}}, \emph {et~al.},\ }\href
  {https://doi.org/10.1038/s41586-024-07252-z} {\bibfield  {journal} {\bibinfo
  {journal} {Nature}\ }\textbf {\bibinfo {volume} {629}},\ \bibinfo {pages}
  {573} (\bibinfo {year} {2024})}\BibitemShut {NoStop}%
\bibitem [{\citenamefont {Purcell}(1946)}]{purcell1946}%
  \BibitemOpen
  \bibfield  {author} {\bibinfo {author} {\bibfnamefont {E.~M.}\ \bibnamefont
  {Purcell}},\ }\href@noop {} {\bibfield  {journal} {\bibinfo  {journal}
  {Physical Review}\ }\textbf {\bibinfo {volume} {69}},\ \bibinfo {pages} {681}
  (\bibinfo {year} {1946})}\BibitemShut {NoStop}%
\bibitem [{\citenamefont {Reiserer}\ and\ \citenamefont
  {Rempe}(2015)}]{reiserer2015}%
  \BibitemOpen
  \bibfield  {author} {\bibinfo {author} {\bibfnamefont {A.}~\bibnamefont
  {Reiserer}}\ and\ \bibinfo {author} {\bibfnamefont {G.}~\bibnamefont
  {Rempe}},\ }\href@noop {} {\bibfield  {journal} {\bibinfo  {journal} {Reviews
  of Modern Physics}\ }\textbf {\bibinfo {volume} {87}},\ \bibinfo {pages}
  {1379} (\bibinfo {year} {2015})}\BibitemShut {NoStop}%
\bibitem [{\citenamefont {Thompson}\ \emph {et~al.}(2013)\citenamefont
  {Thompson}, \citenamefont {Tiecke}, \citenamefont {de~Leon}, \citenamefont
  {Feist}, \citenamefont {Akimov}, \citenamefont {Gullans}, \citenamefont
  {Zibrov}, \citenamefont {Vuleti{\'c}},\ and\ \citenamefont
  {Lukin}}]{thompson2013}%
  \BibitemOpen
  \bibfield  {author} {\bibinfo {author} {\bibfnamefont {J.~D.}\ \bibnamefont
  {Thompson}}, \bibinfo {author} {\bibfnamefont {T.~G.}\ \bibnamefont
  {Tiecke}}, \bibinfo {author} {\bibfnamefont {N.~P.}\ \bibnamefont {de~Leon}},
  \bibinfo {author} {\bibfnamefont {J.}~\bibnamefont {Feist}}, \bibinfo
  {author} {\bibfnamefont {A.~V.}\ \bibnamefont {Akimov}}, \bibinfo {author}
  {\bibfnamefont {M.}~\bibnamefont {Gullans}}, \bibinfo {author} {\bibfnamefont
  {A.~S.}\ \bibnamefont {Zibrov}}, \bibinfo {author} {\bibfnamefont
  {V.}~\bibnamefont {Vuleti{\'c}}},\ and\ \bibinfo {author} {\bibfnamefont
  {M.~D.}\ \bibnamefont {Lukin}},\ }\href@noop {} {\bibfield  {journal}
  {\bibinfo  {journal} {Science}\ }\textbf {\bibinfo {volume} {340}},\ \bibinfo
  {pages} {1202} (\bibinfo {year} {2013})}\BibitemShut {NoStop}%
\bibitem [{\citenamefont {Tiecke}\ \emph {et~al.}(2014)\citenamefont {Tiecke},
  \citenamefont {Thompson}, \citenamefont {de~Leon}, \citenamefont {Liu},
  \citenamefont {Vuleti{\'c}},\ and\ \citenamefont {Lukin}}]{tiecke2014}%
  \BibitemOpen
  \bibfield  {author} {\bibinfo {author} {\bibfnamefont {T.~G.}\ \bibnamefont
  {Tiecke}}, \bibinfo {author} {\bibfnamefont {J.~D.}\ \bibnamefont
  {Thompson}}, \bibinfo {author} {\bibfnamefont {N.~P.}\ \bibnamefont
  {de~Leon}}, \bibinfo {author} {\bibfnamefont {L.~R.}\ \bibnamefont {Liu}},
  \bibinfo {author} {\bibfnamefont {V.}~\bibnamefont {Vuleti{\'c}}},\ and\
  \bibinfo {author} {\bibfnamefont {M.~D.}\ \bibnamefont {Lukin}},\ }\href@noop
  {} {\bibfield  {journal} {\bibinfo  {journal} {Nature}\ }\textbf {\bibinfo
  {volume} {508}},\ \bibinfo {pages} {241} (\bibinfo {year}
  {2014})}\BibitemShut {NoStop}%
\bibitem [{\citenamefont {Goban}\ \emph {et~al.}(2014)\citenamefont {Goban},
  \citenamefont {Hung}, \citenamefont {Yu}, \citenamefont {Hood}, \citenamefont
  {Muniz}, \citenamefont {Lee}, \citenamefont {Martin}, \citenamefont
  {McClung}, \citenamefont {Choi}, \citenamefont {Chang}, \citenamefont
  {Painter},\ and\ \citenamefont {Kimble}}]{goban2014}%
  \BibitemOpen
  \bibfield  {author} {\bibinfo {author} {\bibfnamefont {A.}~\bibnamefont
  {Goban}}, \bibinfo {author} {\bibfnamefont {C.-L.}\ \bibnamefont {Hung}},
  \bibinfo {author} {\bibfnamefont {S.-P.}\ \bibnamefont {Yu}}, \bibinfo
  {author} {\bibfnamefont {J.~D.}\ \bibnamefont {Hood}}, \bibinfo {author}
  {\bibfnamefont {J.~A.}\ \bibnamefont {Muniz}}, \bibinfo {author}
  {\bibfnamefont {J.~H.}\ \bibnamefont {Lee}}, \bibinfo {author} {\bibfnamefont
  {M.~J.}\ \bibnamefont {Martin}}, \bibinfo {author} {\bibfnamefont {A.~C.}\
  \bibnamefont {McClung}}, \bibinfo {author} {\bibfnamefont {K.~S.}\
  \bibnamefont {Choi}}, \bibinfo {author} {\bibfnamefont {D.~E.}\ \bibnamefont
  {Chang}}, \bibinfo {author} {\bibfnamefont {O.}~\bibnamefont {Painter}},\
  and\ \bibinfo {author} {\bibfnamefont {H.~J.}\ \bibnamefont {Kimble}},\
  }\href@noop {} {\bibfield  {journal} {\bibinfo  {journal} {Nature
  Communications}\ }\textbf {\bibinfo {volume} {5}},\ \bibinfo {pages} {3808}
  (\bibinfo {year} {2014})}\BibitemShut {NoStop}%
\bibitem [{\citenamefont {Samutpraphoot}\ \emph {et~al.}(2020)\citenamefont
  {Samutpraphoot}, \citenamefont {{\DJ}or{\dj}evi{\'c}}, \citenamefont {Ocola},
  \citenamefont {Bernien}, \citenamefont {Senko}, \citenamefont {Vuleti{\'c}},\
  and\ \citenamefont {Lukin}}]{samutpraphoot2020}%
  \BibitemOpen
  \bibfield  {author} {\bibinfo {author} {\bibfnamefont {P.}~\bibnamefont
  {Samutpraphoot}}, \bibinfo {author} {\bibfnamefont {T.}~\bibnamefont
  {{\DJ}or{\dj}evi{\'c}}}, \bibinfo {author} {\bibfnamefont {P.~L.}\
  \bibnamefont {Ocola}}, \bibinfo {author} {\bibfnamefont {H.}~\bibnamefont
  {Bernien}}, \bibinfo {author} {\bibfnamefont {C.}~\bibnamefont {Senko}},
  \bibinfo {author} {\bibfnamefont {V.}~\bibnamefont {Vuleti{\'c}}},\ and\
  \bibinfo {author} {\bibfnamefont {M.~D.}\ \bibnamefont {Lukin}},\ }\href@noop
  {} {\bibfield  {journal} {\bibinfo  {journal} {Physical Review Letters}\
  }\textbf {\bibinfo {volume} {124}},\ \bibinfo {pages} {063602} (\bibinfo
  {year} {2020})}\BibitemShut {NoStop}%
\bibitem [{\citenamefont {{\DJ}or{\dj}evi{\'c}}\ \emph
  {et~al.}(2021)\citenamefont {{\DJ}or{\dj}evi{\'c}}, \citenamefont
  {Samutpraphoot}, \citenamefont {Ocola}, \citenamefont {Bernien},
  \citenamefont {Grinkemeyer}, \citenamefont {Dimitrova}, \citenamefont
  {Vuleti{\'c}},\ and\ \citenamefont {Lukin}}]{dordevic2021}%
  \BibitemOpen
  \bibfield  {author} {\bibinfo {author} {\bibfnamefont {T.}~\bibnamefont
  {{\DJ}or{\dj}evi{\'c}}}, \bibinfo {author} {\bibfnamefont {P.}~\bibnamefont
  {Samutpraphoot}}, \bibinfo {author} {\bibfnamefont {P.~L.}\ \bibnamefont
  {Ocola}}, \bibinfo {author} {\bibfnamefont {H.}~\bibnamefont {Bernien}},
  \bibinfo {author} {\bibfnamefont {B.}~\bibnamefont {Grinkemeyer}}, \bibinfo
  {author} {\bibfnamefont {I.}~\bibnamefont {Dimitrova}}, \bibinfo {author}
  {\bibfnamefont {V.}~\bibnamefont {Vuleti{\'c}}},\ and\ \bibinfo {author}
  {\bibfnamefont {M.~D.}\ \bibnamefont {Lukin}},\ }\href@noop {} {\bibfield
  {journal} {\bibinfo  {journal} {Science}\ }\textbf {\bibinfo {volume}
  {373}},\ \bibinfo {pages} {1511} (\bibinfo {year} {2021})}\BibitemShut
  {NoStop}%
\bibitem [{\citenamefont {Huie}\ \emph {et~al.}(2021)\citenamefont {Huie},
  \citenamefont {Menon}, \citenamefont {Bernien},\ and\ \citenamefont
  {Covey}}]{huie2021}%
  \BibitemOpen
  \bibfield  {author} {\bibinfo {author} {\bibfnamefont {W.}~\bibnamefont
  {Huie}}, \bibinfo {author} {\bibfnamefont {S.~G.}\ \bibnamefont {Menon}},
  \bibinfo {author} {\bibfnamefont {H.}~\bibnamefont {Bernien}},\ and\ \bibinfo
  {author} {\bibfnamefont {J.~P.}\ \bibnamefont {Covey}},\ }\href@noop {}
  {\bibfield  {journal} {\bibinfo  {journal} {Physical Review Research}\
  }\textbf {\bibinfo {volume} {3}},\ \bibinfo {pages} {043154} (\bibinfo {year}
  {2021})}\BibitemShut {NoStop}%
\bibitem [{\citenamefont {Jensen}\ and\ \citenamefont
  {Sigmund}(2011)}]{jensen2011}%
  \BibitemOpen
  \bibfield  {author} {\bibinfo {author} {\bibfnamefont {J.~S.}\ \bibnamefont
  {Jensen}}\ and\ \bibinfo {author} {\bibfnamefont {O.}~\bibnamefont
  {Sigmund}},\ }\href@noop {} {\bibfield  {journal} {\bibinfo  {journal} {Laser
  \& Photonics Reviews}\ }\textbf {\bibinfo {volume} {5}},\ \bibinfo {pages}
  {308} (\bibinfo {year} {2011})}\BibitemShut {NoStop}%
\bibitem [{\citenamefont {Sigmund}\ and\ \citenamefont
  {Maute}(2013)}]{sigmund2013}%
  \BibitemOpen
  \bibfield  {author} {\bibinfo {author} {\bibfnamefont {O.}~\bibnamefont
  {Sigmund}}\ and\ \bibinfo {author} {\bibfnamefont {K.}~\bibnamefont
  {Maute}},\ }\href@noop {} {\bibfield  {journal} {\bibinfo  {journal}
  {Structural and Multidisciplinary Optimization}\ }\textbf {\bibinfo {volume}
  {48}},\ \bibinfo {pages} {1031} (\bibinfo {year} {2013})}\BibitemShut
  {NoStop}%
\bibitem [{\citenamefont {Molesky}\ \emph {et~al.}(2018)\citenamefont
  {Molesky}, \citenamefont {Lin}, \citenamefont {Piggott}, \citenamefont {Jin},
  \citenamefont {Vu{\v c}kovi{\'c}},\ and\ \citenamefont
  {Rodriguez}}]{molesky2018}%
  \BibitemOpen
  \bibfield  {author} {\bibinfo {author} {\bibfnamefont {S.}~\bibnamefont
  {Molesky}}, \bibinfo {author} {\bibfnamefont {Z.}~\bibnamefont {Lin}},
  \bibinfo {author} {\bibfnamefont {A.~Y.}\ \bibnamefont {Piggott}}, \bibinfo
  {author} {\bibfnamefont {W.}~\bibnamefont {Jin}}, \bibinfo {author}
  {\bibfnamefont {J.}~\bibnamefont {Vu{\v c}kovi{\'c}}},\ and\ \bibinfo
  {author} {\bibfnamefont {A.~W.}\ \bibnamefont {Rodriguez}},\ }\href@noop {}
  {\bibfield  {journal} {\bibinfo  {journal} {Nature Photonics}\ }\textbf
  {\bibinfo {volume} {12}},\ \bibinfo {pages} {659} (\bibinfo {year}
  {2018})}\BibitemShut {NoStop}%
\bibitem [{\citenamefont {Hughes}\ \emph {et~al.}(2018)\citenamefont {Hughes},
  \citenamefont {Minkov}, \citenamefont {Williamson},\ and\ \citenamefont
  {Fan}}]{hughes2018}%
  \BibitemOpen
  \bibfield  {author} {\bibinfo {author} {\bibfnamefont {T.~W.}\ \bibnamefont
  {Hughes}}, \bibinfo {author} {\bibfnamefont {M.}~\bibnamefont {Minkov}},
  \bibinfo {author} {\bibfnamefont {I.~A.~D.}\ \bibnamefont {Williamson}},\
  and\ \bibinfo {author} {\bibfnamefont {S.}~\bibnamefont {Fan}},\ }\href@noop
  {} {\bibfield  {journal} {\bibinfo  {journal} {ACS Photonics}\ }\textbf
  {\bibinfo {volume} {5}},\ \bibinfo {pages} {4781} (\bibinfo {year}
  {2018})}\BibitemShut {NoStop}%
\bibitem [{\citenamefont {Christiansen}\ and\ \citenamefont
  {Sigmund}(2021)}]{christiansen2021}%
  \BibitemOpen
  \bibfield  {author} {\bibinfo {author} {\bibfnamefont {R.~E.}\ \bibnamefont
  {Christiansen}}\ and\ \bibinfo {author} {\bibfnamefont {O.}~\bibnamefont
  {Sigmund}},\ }\href@noop {} {\bibfield  {journal} {\bibinfo  {journal}
  {Journal of the Optical Society of America B}\ }\textbf {\bibinfo {volume}
  {38}},\ \bibinfo {pages} {496} (\bibinfo {year} {2021})}\BibitemShut
  {NoStop}%
\bibitem [{\citenamefont {Piggott}\ \emph {et~al.}(2015)\citenamefont
  {Piggott}, \citenamefont {Lu}, \citenamefont {Lagoudakis}, \citenamefont
  {Petykiewicz}, \citenamefont {Babinec},\ and\ \citenamefont {Vu{\v
  c}kovi{\'c}}}]{piggott2015}%
  \BibitemOpen
  \bibfield  {author} {\bibinfo {author} {\bibfnamefont {A.~Y.}\ \bibnamefont
  {Piggott}}, \bibinfo {author} {\bibfnamefont {J.}~\bibnamefont {Lu}},
  \bibinfo {author} {\bibfnamefont {K.~G.}\ \bibnamefont {Lagoudakis}},
  \bibinfo {author} {\bibfnamefont {J.}~\bibnamefont {Petykiewicz}}, \bibinfo
  {author} {\bibfnamefont {T.~M.}\ \bibnamefont {Babinec}},\ and\ \bibinfo
  {author} {\bibfnamefont {J.}~\bibnamefont {Vu{\v c}kovi{\'c}}},\ }\href@noop
  {} {\bibfield  {journal} {\bibinfo  {journal} {Nature Photonics}\ }\textbf
  {\bibinfo {volume} {9}},\ \bibinfo {pages} {374} (\bibinfo {year}
  {2015})}\BibitemShut {NoStop}%
\bibitem [{\citenamefont {Sell}\ \emph {et~al.}(2017)\citenamefont {Sell},
  \citenamefont {Yang}, \citenamefont {Doshay}, \citenamefont {Yang},\ and\
  \citenamefont {Fan}}]{sell2017}%
  \BibitemOpen
  \bibfield  {author} {\bibinfo {author} {\bibfnamefont {D.}~\bibnamefont
  {Sell}}, \bibinfo {author} {\bibfnamefont {J.}~\bibnamefont {Yang}}, \bibinfo
  {author} {\bibfnamefont {S.}~\bibnamefont {Doshay}}, \bibinfo {author}
  {\bibfnamefont {R.}~\bibnamefont {Yang}},\ and\ \bibinfo {author}
  {\bibfnamefont {J.~A.}\ \bibnamefont {Fan}},\ }\href@noop {} {\bibfield
  {journal} {\bibinfo  {journal} {Nano Letters}\ }\textbf {\bibinfo {volume}
  {17}},\ \bibinfo {pages} {3752} (\bibinfo {year} {2017})}\BibitemShut
  {NoStop}%
\bibitem [{\citenamefont {Minkov}\ \emph {et~al.}(2020)\citenamefont {Minkov},
  \citenamefont {Williamson}, \citenamefont {Andreani}, \citenamefont {Gerace},
  \citenamefont {Lou}, \citenamefont {Song}, \citenamefont {Hughes},\ and\
  \citenamefont {Fan}}]{minkov2020}%
  \BibitemOpen
  \bibfield  {author} {\bibinfo {author} {\bibfnamefont {M.}~\bibnamefont
  {Minkov}}, \bibinfo {author} {\bibfnamefont {I.~A.~D.}\ \bibnamefont
  {Williamson}}, \bibinfo {author} {\bibfnamefont {L.~C.}\ \bibnamefont
  {Andreani}}, \bibinfo {author} {\bibfnamefont {D.}~\bibnamefont {Gerace}},
  \bibinfo {author} {\bibfnamefont {B.}~\bibnamefont {Lou}}, \bibinfo {author}
  {\bibfnamefont {A.~Y.}\ \bibnamefont {Song}}, \bibinfo {author}
  {\bibfnamefont {T.~W.}\ \bibnamefont {Hughes}},\ and\ \bibinfo {author}
  {\bibfnamefont {S.}~\bibnamefont {Fan}},\ }\href@noop {} {\bibfield
  {journal} {\bibinfo  {journal} {ACS Photonics}\ }\textbf {\bibinfo {volume}
  {7}},\ \bibinfo {pages} {1729} (\bibinfo {year} {2020})}\BibitemShut
  {NoStop}%
\bibitem [{\citenamefont {Lin}\ \emph {et~al.}(2016)\citenamefont {Lin},
  \citenamefont {Liang}, \citenamefont {Lon{\v{c}}ar}, \citenamefont
  {Johnson},\ and\ \citenamefont {Rodriguez}}]{lin2016}%
  \BibitemOpen
  \bibfield  {author} {\bibinfo {author} {\bibfnamefont {Z.}~\bibnamefont
  {Lin}}, \bibinfo {author} {\bibfnamefont {X.}~\bibnamefont {Liang}}, \bibinfo
  {author} {\bibfnamefont {M.}~\bibnamefont {Lon{\v{c}}ar}}, \bibinfo {author}
  {\bibfnamefont {S.~G.}\ \bibnamefont {Johnson}},\ and\ \bibinfo {author}
  {\bibfnamefont {A.~W.}\ \bibnamefont {Rodriguez}},\ }\href
  {https://doi.org/10.1364/OPTICA.3.000233} {\bibfield  {journal} {\bibinfo
  {journal} {Optica}\ }\textbf {\bibinfo {volume} {3}},\ \bibinfo {pages} {233}
  (\bibinfo {year} {2016})}\BibitemShut {NoStop}%
\bibitem [{\citenamefont {Sitzmann}\ \emph {et~al.}(2018)\citenamefont
  {Sitzmann}, \citenamefont {Diamond}, \citenamefont {Peng}, \citenamefont
  {Dun}, \citenamefont {Boyd}, \citenamefont {Heidrich}, \citenamefont
  {Heide},\ and\ \citenamefont {Wetzstein}}]{sitzmann2018}%
  \BibitemOpen
  \bibfield  {author} {\bibinfo {author} {\bibfnamefont {V.}~\bibnamefont
  {Sitzmann}}, \bibinfo {author} {\bibfnamefont {S.}~\bibnamefont {Diamond}},
  \bibinfo {author} {\bibfnamefont {Y.}~\bibnamefont {Peng}}, \bibinfo {author}
  {\bibfnamefont {X.}~\bibnamefont {Dun}}, \bibinfo {author} {\bibfnamefont
  {S.}~\bibnamefont {Boyd}}, \bibinfo {author} {\bibfnamefont {W.}~\bibnamefont
  {Heidrich}}, \bibinfo {author} {\bibfnamefont {F.}~\bibnamefont {Heide}},\
  and\ \bibinfo {author} {\bibfnamefont {G.}~\bibnamefont {Wetzstein}},\ }\href
  {https://doi.org/10.1145/3197517.3201333} {\bibfield  {journal} {\bibinfo
  {journal} {ACM Transactions on Graphics}\ }\textbf {\bibinfo {volume} {37}},\
  \bibinfo {pages} {114} (\bibinfo {year} {2018})}\BibitemShut {NoStop}%
\bibitem [{\citenamefont {Chakravarthi}\ \emph {et~al.}(2020)\citenamefont
  {Chakravarthi}, \citenamefont {Chao}, \citenamefont {Pederson}, \citenamefont
  {Molesky}, \citenamefont {Ivanov}, \citenamefont {Hestroffer}, \citenamefont
  {Hatami}, \citenamefont {Rodriguez},\ and\ \citenamefont
  {Fu}}]{chakravarthi2020}%
  \BibitemOpen
  \bibfield  {author} {\bibinfo {author} {\bibfnamefont {S.}~\bibnamefont
  {Chakravarthi}}, \bibinfo {author} {\bibfnamefont {P.}~\bibnamefont {Chao}},
  \bibinfo {author} {\bibfnamefont {C.}~\bibnamefont {Pederson}}, \bibinfo
  {author} {\bibfnamefont {S.}~\bibnamefont {Molesky}}, \bibinfo {author}
  {\bibfnamefont {A.}~\bibnamefont {Ivanov}}, \bibinfo {author} {\bibfnamefont
  {K.}~\bibnamefont {Hestroffer}}, \bibinfo {author} {\bibfnamefont
  {F.}~\bibnamefont {Hatami}}, \bibinfo {author} {\bibfnamefont {A.~W.}\
  \bibnamefont {Rodriguez}},\ and\ \bibinfo {author} {\bibfnamefont {K.-M.~C.}\
  \bibnamefont {Fu}},\ }\href {https://doi.org/10.1364/OPTICA.408611}
  {\bibfield  {journal} {\bibinfo  {journal} {Optica}\ }\textbf {\bibinfo
  {volume} {7}},\ \bibinfo {pages} {1805} (\bibinfo {year} {2020})}\BibitemShut
  {NoStop}%
\bibitem [{\citenamefont {Lin}\ \emph {et~al.}(2021)\citenamefont {Lin},
  \citenamefont {Roques-Carmes}, \citenamefont {Pestourie}, \citenamefont
  {Solja{\v{c}}i{\'c}}, \citenamefont {Majumdar},\ and\ \citenamefont
  {Johnson}}]{lin2021}%
  \BibitemOpen
  \bibfield  {author} {\bibinfo {author} {\bibfnamefont {Z.}~\bibnamefont
  {Lin}}, \bibinfo {author} {\bibfnamefont {C.}~\bibnamefont {Roques-Carmes}},
  \bibinfo {author} {\bibfnamefont {R.}~\bibnamefont {Pestourie}}, \bibinfo
  {author} {\bibfnamefont {M.}~\bibnamefont {Solja{\v{c}}i{\'c}}}, \bibinfo
  {author} {\bibfnamefont {A.}~\bibnamefont {Majumdar}},\ and\ \bibinfo
  {author} {\bibfnamefont {S.~G.}\ \bibnamefont {Johnson}},\ }\href
  {https://doi.org/10.1515/nanoph-2020-0579} {\bibfield  {journal} {\bibinfo
  {journal} {Nanophotonics}\ }\textbf {\bibinfo {volume} {10}},\ \bibinfo
  {pages} {1177} (\bibinfo {year} {2021})}\BibitemShut {NoStop}%
\bibitem [{\citenamefont {Morrison}\ \emph {et~al.}(2024)\citenamefont
  {Morrison}, \citenamefont {Pan},\ and\ \citenamefont
  {Ma}}]{morrisonPhysicsAgnosticInverseDesign2024}%
  \BibitemOpen
  \bibfield  {author} {\bibinfo {author} {\bibfnamefont {N.}~\bibnamefont
  {Morrison}}, \bibinfo {author} {\bibfnamefont {S.}~\bibnamefont {Pan}},\ and\
  \bibinfo {author} {\bibfnamefont {E.~Y.}\ \bibnamefont {Ma}},\ }\href
  {https://doi.org/10.1063/5.0179457} {\bibfield  {journal} {\bibinfo
  {journal} {APL Machine Learning}\ }\textbf {\bibinfo {volume} {2}},\ \bibinfo
  {pages} {016115} (\bibinfo {year} {2024})}\BibitemShut {NoStop}%
\bibitem [{\citenamefont {Morrison}\ and\ \citenamefont
  {Ma}(2025)}]{morrisonEfficiencyMachineLearning2025}%
  \BibitemOpen
  \bibfield  {author} {\bibinfo {author} {\bibfnamefont {N.}~\bibnamefont
  {Morrison}}\ and\ \bibinfo {author} {\bibfnamefont {E.~Y.}\ \bibnamefont
  {Ma}},\ }\href {https://doi.org/10.1063/5.0238444} {\bibfield  {journal}
  {\bibinfo  {journal} {APL Machine Learning}\ }\textbf {\bibinfo {volume}
  {3}},\ \bibinfo {pages} {016101} (\bibinfo {year} {2025})}\BibitemShut
  {NoStop}%
\bibitem [{\citenamefont {Morrison}\ \emph {et~al.}(2025)\citenamefont
  {Morrison}, \citenamefont {He}, \citenamefont {Xie},\ and\ \citenamefont
  {Ma}}]{morrisonRapidInverseDesign2025}%
  \BibitemOpen
  \bibfield  {author} {\bibinfo {author} {\bibfnamefont {N.}~\bibnamefont
  {Morrison}}, \bibinfo {author} {\bibfnamefont {X.}~\bibnamefont {He}},
  \bibinfo {author} {\bibfnamefont {T.}~\bibnamefont {Xie}},\ and\ \bibinfo
  {author} {\bibfnamefont {E.~Y.}\ \bibnamefont {Ma}},\ }\href
  {https://doi.org/10.1103/qlfy-4qhw} {\bibfield  {journal} {\bibinfo
  {journal} {Physical Review Applied}\ }\textbf {\bibinfo {volume} {24}},\
  \bibinfo {pages} {044100} (\bibinfo {year} {2025})}\BibitemShut {NoStop}%
\bibitem [{\citenamefont {Hong}\ \emph {et~al.}(1987)\citenamefont {Hong},
  \citenamefont {Ou},\ and\ \citenamefont {Mandel}}]{hong1987}%
  \BibitemOpen
  \bibfield  {author} {\bibinfo {author} {\bibfnamefont {C.~K.}\ \bibnamefont
  {Hong}}, \bibinfo {author} {\bibfnamefont {Z.~Y.}\ \bibnamefont {Ou}},\ and\
  \bibinfo {author} {\bibfnamefont {L.}~\bibnamefont {Mandel}},\ }\href
  {https://doi.org/10.1103/PhysRevLett.59.2044} {\bibfield  {journal} {\bibinfo
   {journal} {Physical Review Letters}\ }\textbf {\bibinfo {volume} {59}},\
  \bibinfo {pages} {2044} (\bibinfo {year} {1987})}\BibitemShut {NoStop}%
\bibitem [{\citenamefont {Fischer}\ \emph {et~al.}(2016)\citenamefont
  {Fischer}, \citenamefont {M{\"u}ller}, \citenamefont {Lagoudakis},\ and\
  \citenamefont {Vu{\v{c}}kovi{\'c}}}]{fischer2016}%
  \BibitemOpen
  \bibfield  {author} {\bibinfo {author} {\bibfnamefont {K.~A.}\ \bibnamefont
  {Fischer}}, \bibinfo {author} {\bibfnamefont {K.}~\bibnamefont {M{\"u}ller}},
  \bibinfo {author} {\bibfnamefont {K.~G.}\ \bibnamefont {Lagoudakis}},\ and\
  \bibinfo {author} {\bibfnamefont {J.}~\bibnamefont {Vu{\v{c}}kovi{\'c}}},\
  }\href@noop {} {\bibfield  {journal} {\bibinfo  {journal} {New Journal of
  Physics}\ }\textbf {\bibinfo {volume} {18}},\ \bibinfo {pages} {113053}
  (\bibinfo {year} {2016})}\BibitemShut {NoStop}%
\bibitem [{\citenamefont {Gustin}\ and\ \citenamefont
  {Hughes}(2018)}]{gustin2018}%
  \BibitemOpen
  \bibfield  {author} {\bibinfo {author} {\bibfnamefont {C.}~\bibnamefont
  {Gustin}}\ and\ \bibinfo {author} {\bibfnamefont {S.}~\bibnamefont
  {Hughes}},\ }\href@noop {} {\bibfield  {journal} {\bibinfo  {journal}
  {Physical Review B}\ }\textbf {\bibinfo {volume} {98}},\ \bibinfo {pages}
  {045309} (\bibinfo {year} {2018})}\BibitemShut {NoStop}%
\bibitem [{\citenamefont {Goto}\ \emph {et~al.}(2019)\citenamefont {Goto},
  \citenamefont {Mizukami}, \citenamefont {Tokunaga},\ and\ \citenamefont
  {Aoki}}]{goto2019}%
  \BibitemOpen
  \bibfield  {author} {\bibinfo {author} {\bibfnamefont {H.}~\bibnamefont
  {Goto}}, \bibinfo {author} {\bibfnamefont {S.}~\bibnamefont {Mizukami}},
  \bibinfo {author} {\bibfnamefont {Y.}~\bibnamefont {Tokunaga}},\ and\
  \bibinfo {author} {\bibfnamefont {T.}~\bibnamefont {Aoki}},\ }\href@noop {}
  {\bibfield  {journal} {\bibinfo  {journal} {Physical Review A}\ }\textbf
  {\bibinfo {volume} {99}},\ \bibinfo {pages} {053843} (\bibinfo {year}
  {2019})}\BibitemShut {NoStop}%
\bibitem [{\citenamefont {Tiecke}\ \emph {et~al.}(2015)\citenamefont {Tiecke},
  \citenamefont {Nayak}, \citenamefont {Thompson}, \citenamefont {Peyronel},
  \citenamefont {de~Leon}, \citenamefont {Vuleti{\'c}},\ and\ \citenamefont
  {Lukin}}]{tiecke2015}%
  \BibitemOpen
  \bibfield  {author} {\bibinfo {author} {\bibfnamefont {T.~G.}\ \bibnamefont
  {Tiecke}}, \bibinfo {author} {\bibfnamefont {K.~P.}\ \bibnamefont {Nayak}},
  \bibinfo {author} {\bibfnamefont {J.~D.}\ \bibnamefont {Thompson}}, \bibinfo
  {author} {\bibfnamefont {T.}~\bibnamefont {Peyronel}}, \bibinfo {author}
  {\bibfnamefont {N.~P.}\ \bibnamefont {de~Leon}}, \bibinfo {author}
  {\bibfnamefont {V.}~\bibnamefont {Vuleti{\'c}}},\ and\ \bibinfo {author}
  {\bibfnamefont {M.~D.}\ \bibnamefont {Lukin}},\ }\href
  {https://doi.org/10.1364/OPTICA.2.000070} {\bibfield  {journal} {\bibinfo
  {journal} {Optica}\ }\textbf {\bibinfo {volume} {2}},\ \bibinfo {pages} {70}
  (\bibinfo {year} {2015})}\BibitemShut {NoStop}%
\bibitem [{\citenamefont {Steck}(2001)}]{steck2001}%
  \BibitemOpen
  \bibfield  {author} {\bibinfo {author} {\bibfnamefont {D.~A.}\ \bibnamefont
  {Steck}},\ }\href@noop {} {\bibinfo {title} {Rubidium 87 {D} line data}}
  (\bibinfo {year} {2001}),\ \bibinfo {note} {available online at
  http://steck.us/alkalidata}\BibitemShut {NoStop}%
\bibitem [{\citenamefont {Young}\ \emph {et~al.}(2022)\citenamefont {Young},
  \citenamefont {Safari}, \citenamefont {Huft}, \citenamefont {Zhang},
  \citenamefont {Oh}, \citenamefont {Chinnarasu},\ and\ \citenamefont
  {Saffman}}]{young2022}%
  \BibitemOpen
  \bibfield  {author} {\bibinfo {author} {\bibfnamefont {C.~B.}\ \bibnamefont
  {Young}}, \bibinfo {author} {\bibfnamefont {A.}~\bibnamefont {Safari}},
  \bibinfo {author} {\bibfnamefont {P.}~\bibnamefont {Huft}}, \bibinfo {author}
  {\bibfnamefont {J.}~\bibnamefont {Zhang}}, \bibinfo {author} {\bibfnamefont
  {E.}~\bibnamefont {Oh}}, \bibinfo {author} {\bibfnamefont {R.}~\bibnamefont
  {Chinnarasu}},\ and\ \bibinfo {author} {\bibfnamefont {M.}~\bibnamefont
  {Saffman}},\ }\href@noop {} {\bibfield  {journal} {\bibinfo  {journal}
  {Applied Physics B}\ }\textbf {\bibinfo {volume} {128}},\ \bibinfo {pages}
  {151} (\bibinfo {year} {2022})}\BibitemShut {NoStop}%
\bibitem [{\citenamefont {Sinclair}\ \emph {et~al.}(2025)\citenamefont
  {Sinclair}, \citenamefont {Ramette}, \citenamefont {Grinkemeyer},
  \citenamefont {Bluvstein}, \citenamefont {Lukin},\ and\ \citenamefont
  {Vuleti{\'c}}}]{sinclair2025}%
  \BibitemOpen
  \bibfield  {author} {\bibinfo {author} {\bibfnamefont {J.}~\bibnamefont
  {Sinclair}}, \bibinfo {author} {\bibfnamefont {J.}~\bibnamefont {Ramette}},
  \bibinfo {author} {\bibfnamefont {B.}~\bibnamefont {Grinkemeyer}}, \bibinfo
  {author} {\bibfnamefont {D.}~\bibnamefont {Bluvstein}}, \bibinfo {author}
  {\bibfnamefont {M.~D.}\ \bibnamefont {Lukin}},\ and\ \bibinfo {author}
  {\bibfnamefont {V.}~\bibnamefont {Vuleti{\'c}}},\ }\href@noop {} {\bibfield
  {journal} {\bibinfo  {journal} {Physical Review Research}\ }\textbf {\bibinfo
  {volume} {7}},\ \bibinfo {pages} {013313} (\bibinfo {year}
  {2025})}\BibitemShut {NoStop}%
\bibitem [{\citenamefont {Uppu}\ \emph {et~al.}(2020)\citenamefont {Uppu},
  \citenamefont {Pedersen}, \citenamefont {Wang}, \citenamefont {Olesen},
  \citenamefont {Papon}, \citenamefont {Zhou}, \citenamefont {Midolo},
  \citenamefont {Scholz}, \citenamefont {Wieck}, \citenamefont {Ludwig},\ and\
  \citenamefont {Lodahl}}]{uppu2020}%
  \BibitemOpen
  \bibfield  {author} {\bibinfo {author} {\bibfnamefont {R.}~\bibnamefont
  {Uppu}}, \bibinfo {author} {\bibfnamefont {F.~T.}\ \bibnamefont {Pedersen}},
  \bibinfo {author} {\bibfnamefont {Y.}~\bibnamefont {Wang}}, \bibinfo {author}
  {\bibfnamefont {C.~T.}\ \bibnamefont {Olesen}}, \bibinfo {author}
  {\bibfnamefont {C.}~\bibnamefont {Papon}}, \bibinfo {author} {\bibfnamefont
  {X.}~\bibnamefont {Zhou}}, \bibinfo {author} {\bibfnamefont {L.}~\bibnamefont
  {Midolo}}, \bibinfo {author} {\bibfnamefont {S.}~\bibnamefont {Scholz}},
  \bibinfo {author} {\bibfnamefont {A.~D.}\ \bibnamefont {Wieck}}, \bibinfo
  {author} {\bibfnamefont {A.}~\bibnamefont {Ludwig}},\ and\ \bibinfo {author}
  {\bibfnamefont {P.}~\bibnamefont {Lodahl}},\ }\href
  {https://doi.org/10.1126/sciadv.abc8268} {\bibfield  {journal} {\bibinfo
  {journal} {Science Advances}\ }\textbf {\bibinfo {volume} {6}},\ \bibinfo
  {pages} {eabc8268} (\bibinfo {year} {2020})}\BibitemShut {NoStop}%
\bibitem [{\citenamefont {Ding}\ \emph {et~al.}(2016)\citenamefont {Ding},
  \citenamefont {He}, \citenamefont {Duan}, \citenamefont {Gregersen},
  \citenamefont {Chen}, \citenamefont {Unsleber}, \citenamefont {Maier},
  \citenamefont {Schneider}, \citenamefont {Kamp}, \citenamefont {H{\"o}fling},
  \citenamefont {Lu},\ and\ \citenamefont {Pan}}]{ding2016}%
  \BibitemOpen
  \bibfield  {author} {\bibinfo {author} {\bibfnamefont {X.}~\bibnamefont
  {Ding}}, \bibinfo {author} {\bibfnamefont {Y.}~\bibnamefont {He}}, \bibinfo
  {author} {\bibfnamefont {Z.-C.}\ \bibnamefont {Duan}}, \bibinfo {author}
  {\bibfnamefont {N.}~\bibnamefont {Gregersen}}, \bibinfo {author}
  {\bibfnamefont {M.-C.}\ \bibnamefont {Chen}}, \bibinfo {author}
  {\bibfnamefont {S.}~\bibnamefont {Unsleber}}, \bibinfo {author}
  {\bibfnamefont {S.}~\bibnamefont {Maier}}, \bibinfo {author} {\bibfnamefont
  {C.}~\bibnamefont {Schneider}}, \bibinfo {author} {\bibfnamefont
  {M.}~\bibnamefont {Kamp}}, \bibinfo {author} {\bibfnamefont {S.}~\bibnamefont
  {H{\"o}fling}}, \bibinfo {author} {\bibfnamefont {C.-Y.}\ \bibnamefont
  {Lu}},\ and\ \bibinfo {author} {\bibfnamefont {J.-W.}\ \bibnamefont {Pan}},\
  }\href {https://doi.org/10.1103/PhysRevLett.116.020401} {\bibfield  {journal}
  {\bibinfo  {journal} {Physical Review Letters}\ }\textbf {\bibinfo {volume}
  {116}},\ \bibinfo {pages} {020401} (\bibinfo {year} {2016})}\BibitemShut
  {NoStop}%
\bibitem [{\citenamefont {Korzh}\ \emph {et~al.}(2020)\citenamefont {Korzh},
  \citenamefont {Zhao}, \citenamefont {Allmaras}, \citenamefont {Frasca},
  \citenamefont {Autry}, \citenamefont {Bersin}, \citenamefont {Beyer},
  \citenamefont {Briggs}, \citenamefont {Bumble}, \citenamefont {Colangelo},
  \citenamefont {Crouch}, \citenamefont {Dane}, \citenamefont {Gerrits},
  \citenamefont {Lita}, \citenamefont {Marsili}, \citenamefont {Moody},
  \citenamefont {Pe{\~n}a}, \citenamefont {Ramirez}, \citenamefont {Rezac},
  \citenamefont {Sinclair}, \citenamefont {Stevens}, \citenamefont {Velasco},
  \citenamefont {Verma}, \citenamefont {Wollman}, \citenamefont {Xie},
  \citenamefont {Zhu}, \citenamefont {Hale}, \citenamefont {Spiropulu},
  \citenamefont {Silverman}, \citenamefont {Mirin}, \citenamefont {Nam},
  \citenamefont {Kozorezov}, \citenamefont {Shaw},\ and\ \citenamefont
  {Berggren}}]{korzh2020}%
  \BibitemOpen
  \bibfield  {author} {\bibinfo {author} {\bibfnamefont {B.}~\bibnamefont
  {Korzh}}, \bibinfo {author} {\bibfnamefont {Q.-Y.}\ \bibnamefont {Zhao}},
  \bibinfo {author} {\bibfnamefont {J.~P.}\ \bibnamefont {Allmaras}}, \bibinfo
  {author} {\bibfnamefont {S.}~\bibnamefont {Frasca}}, \bibinfo {author}
  {\bibfnamefont {T.~M.}\ \bibnamefont {Autry}}, \bibinfo {author}
  {\bibfnamefont {E.~A.}\ \bibnamefont {Bersin}}, \bibinfo {author}
  {\bibfnamefont {A.~D.}\ \bibnamefont {Beyer}}, \bibinfo {author}
  {\bibfnamefont {R.~M.}\ \bibnamefont {Briggs}}, \bibinfo {author}
  {\bibfnamefont {B.}~\bibnamefont {Bumble}}, \bibinfo {author} {\bibfnamefont
  {M.}~\bibnamefont {Colangelo}}, \bibinfo {author} {\bibfnamefont {G.~M.}\
  \bibnamefont {Crouch}}, \bibinfo {author} {\bibfnamefont {A.~E.}\
  \bibnamefont {Dane}}, \bibinfo {author} {\bibfnamefont {T.}~\bibnamefont
  {Gerrits}}, \bibinfo {author} {\bibfnamefont {A.~E.}\ \bibnamefont {Lita}},
  \bibinfo {author} {\bibfnamefont {F.}~\bibnamefont {Marsili}}, \bibinfo
  {author} {\bibfnamefont {G.}~\bibnamefont {Moody}}, \bibinfo {author}
  {\bibfnamefont {C.}~\bibnamefont {Pe{\~n}a}}, \bibinfo {author}
  {\bibfnamefont {E.}~\bibnamefont {Ramirez}}, \bibinfo {author} {\bibfnamefont
  {J.~D.}\ \bibnamefont {Rezac}}, \bibinfo {author} {\bibfnamefont
  {N.}~\bibnamefont {Sinclair}}, \bibinfo {author} {\bibfnamefont {M.~J.}\
  \bibnamefont {Stevens}}, \bibinfo {author} {\bibfnamefont {A.~E.}\
  \bibnamefont {Velasco}}, \bibinfo {author} {\bibfnamefont {V.~B.}\
  \bibnamefont {Verma}}, \bibinfo {author} {\bibfnamefont {E.~E.}\ \bibnamefont
  {Wollman}}, \bibinfo {author} {\bibfnamefont {S.}~\bibnamefont {Xie}},
  \bibinfo {author} {\bibfnamefont {D.}~\bibnamefont {Zhu}}, \bibinfo {author}
  {\bibfnamefont {P.~D.}\ \bibnamefont {Hale}}, \bibinfo {author}
  {\bibfnamefont {M.}~\bibnamefont {Spiropulu}}, \bibinfo {author}
  {\bibfnamefont {K.~L.}\ \bibnamefont {Silverman}}, \bibinfo {author}
  {\bibfnamefont {R.~P.}\ \bibnamefont {Mirin}}, \bibinfo {author}
  {\bibfnamefont {S.~W.}\ \bibnamefont {Nam}}, \bibinfo {author} {\bibfnamefont
  {A.~G.}\ \bibnamefont {Kozorezov}}, \bibinfo {author} {\bibfnamefont {M.~D.}\
  \bibnamefont {Shaw}},\ and\ \bibinfo {author} {\bibfnamefont {K.~K.}\
  \bibnamefont {Berggren}},\ }\href {https://doi.org/10.1038/s41566-020-0589-x}
  {\bibfield  {journal} {\bibinfo  {journal} {Nature Photonics}\ }\textbf
  {\bibinfo {volume} {14}},\ \bibinfo {pages} {250} (\bibinfo {year}
  {2020})}\BibitemShut {NoStop}%
\bibitem [{\citenamefont {Esmaeil~Zadeh}\ \emph {et~al.}(2020)\citenamefont
  {Esmaeil~Zadeh}, \citenamefont {Los}, \citenamefont {Gourgues}, \citenamefont
  {Chang}, \citenamefont {Elshaari}, \citenamefont {Zichi}, \citenamefont {van
  Staaden}, \citenamefont {Swens}, \citenamefont {Kalhor}, \citenamefont
  {Guardiani}, \citenamefont {Meng}, \citenamefont {Zou}, \citenamefont
  {Dobrovolskiy}, \citenamefont {Fognini}, \citenamefont {Schaart},
  \citenamefont {Dalacu}, \citenamefont {Poole}, \citenamefont {Reimer},
  \citenamefont {Hu}, \citenamefont {Pereira}, \citenamefont {Zwiller},\ and\
  \citenamefont {Dorenbos}}]{esmaeilzadeh2020}%
  \BibitemOpen
  \bibfield  {author} {\bibinfo {author} {\bibfnamefont {I.}~\bibnamefont
  {Esmaeil~Zadeh}}, \bibinfo {author} {\bibfnamefont {J.~W.~N.}\ \bibnamefont
  {Los}}, \bibinfo {author} {\bibfnamefont {R.~B.~M.}\ \bibnamefont
  {Gourgues}}, \bibinfo {author} {\bibfnamefont {J.}~\bibnamefont {Chang}},
  \bibinfo {author} {\bibfnamefont {A.~W.}\ \bibnamefont {Elshaari}}, \bibinfo
  {author} {\bibfnamefont {J.~R.}\ \bibnamefont {Zichi}}, \bibinfo {author}
  {\bibfnamefont {Y.~J.}\ \bibnamefont {van Staaden}}, \bibinfo {author}
  {\bibfnamefont {J.~P.~E.}\ \bibnamefont {Swens}}, \bibinfo {author}
  {\bibfnamefont {N.}~\bibnamefont {Kalhor}}, \bibinfo {author} {\bibfnamefont
  {A.}~\bibnamefont {Guardiani}}, \bibinfo {author} {\bibfnamefont
  {Y.}~\bibnamefont {Meng}}, \bibinfo {author} {\bibfnamefont {K.}~\bibnamefont
  {Zou}}, \bibinfo {author} {\bibfnamefont {S.}~\bibnamefont {Dobrovolskiy}},
  \bibinfo {author} {\bibfnamefont {A.~W.}\ \bibnamefont {Fognini}}, \bibinfo
  {author} {\bibfnamefont {D.~R.}\ \bibnamefont {Schaart}}, \bibinfo {author}
  {\bibfnamefont {D.}~\bibnamefont {Dalacu}}, \bibinfo {author} {\bibfnamefont
  {P.~J.}\ \bibnamefont {Poole}}, \bibinfo {author} {\bibfnamefont {M.~E.}\
  \bibnamefont {Reimer}}, \bibinfo {author} {\bibfnamefont {X.}~\bibnamefont
  {Hu}}, \bibinfo {author} {\bibfnamefont {S.~F.}\ \bibnamefont {Pereira}},
  \bibinfo {author} {\bibfnamefont {V.}~\bibnamefont {Zwiller}},\ and\ \bibinfo
  {author} {\bibfnamefont {S.~N.}\ \bibnamefont {Dorenbos}},\ }\href
  {https://doi.org/10.1021/acsphotonics.0c00433} {\bibfield  {journal}
  {\bibinfo  {journal} {ACS Photonics}\ }\textbf {\bibinfo {volume} {7}},\
  \bibinfo {pages} {1780} (\bibinfo {year} {2020})}\BibitemShut {NoStop}%
\bibitem [{\citenamefont {Khan}\ \emph {et~al.}(2011)\citenamefont {Khan},
  \citenamefont {Babinec}, \citenamefont {McCutcheon}, \citenamefont
  {Deotare},\ and\ \citenamefont {Lon{\v{c}}ar}}]{khan2011}%
  \BibitemOpen
  \bibfield  {author} {\bibinfo {author} {\bibfnamefont {M.}~\bibnamefont
  {Khan}}, \bibinfo {author} {\bibfnamefont {T.}~\bibnamefont {Babinec}},
  \bibinfo {author} {\bibfnamefont {M.~W.}\ \bibnamefont {McCutcheon}},
  \bibinfo {author} {\bibfnamefont {P.}~\bibnamefont {Deotare}},\ and\ \bibinfo
  {author} {\bibfnamefont {M.}~\bibnamefont {Lon{\v{c}}ar}},\ }\href@noop {}
  {\bibfield  {journal} {\bibinfo  {journal} {Optics Letters}\ }\textbf
  {\bibinfo {volume} {36}},\ \bibinfo {pages} {421} (\bibinfo {year}
  {2011})}\BibitemShut {NoStop}%
\bibitem [{\citenamefont {Yu}\ \emph {et~al.}(2014)\citenamefont {Yu},
  \citenamefont {Hood}, \citenamefont {Muniz}, \citenamefont {Martin},
  \citenamefont {Norte}, \citenamefont {Hung}, \citenamefont {Meenehan},
  \citenamefont {Cohen}, \citenamefont {Painter},\ and\ \citenamefont
  {Kimble}}]{yu2014}%
  \BibitemOpen
  \bibfield  {author} {\bibinfo {author} {\bibfnamefont {S.-P.}\ \bibnamefont
  {Yu}}, \bibinfo {author} {\bibfnamefont {J.~D.}\ \bibnamefont {Hood}},
  \bibinfo {author} {\bibfnamefont {J.~A.}\ \bibnamefont {Muniz}}, \bibinfo
  {author} {\bibfnamefont {M.~J.}\ \bibnamefont {Martin}}, \bibinfo {author}
  {\bibfnamefont {R.}~\bibnamefont {Norte}}, \bibinfo {author} {\bibfnamefont
  {C.-L.}\ \bibnamefont {Hung}}, \bibinfo {author} {\bibfnamefont {S.~M.}\
  \bibnamefont {Meenehan}}, \bibinfo {author} {\bibfnamefont {J.~D.}\
  \bibnamefont {Cohen}}, \bibinfo {author} {\bibfnamefont {O.}~\bibnamefont
  {Painter}},\ and\ \bibinfo {author} {\bibfnamefont {H.~J.}\ \bibnamefont
  {Kimble}},\ }\href@noop {} {\bibfield  {journal} {\bibinfo  {journal}
  {Applied Physics Letters}\ }\textbf {\bibinfo {volume} {104}},\ \bibinfo
  {pages} {111103} (\bibinfo {year} {2014})}\BibitemShut {NoStop}%
\bibitem [{\citenamefont {Grutter}\ \emph {et~al.}(2015)\citenamefont
  {Grutter}, \citenamefont {Davan{\c{c}}o},\ and\ \citenamefont
  {Srinivasan}}]{grutter2015}%
  \BibitemOpen
  \bibfield  {author} {\bibinfo {author} {\bibfnamefont {K.~E.}\ \bibnamefont
  {Grutter}}, \bibinfo {author} {\bibfnamefont {M.~I.}\ \bibnamefont
  {Davan{\c{c}}o}},\ and\ \bibinfo {author} {\bibfnamefont {K.}~\bibnamefont
  {Srinivasan}},\ }\href@noop {} {\bibfield  {journal} {\bibinfo  {journal}
  {Optica}\ }\textbf {\bibinfo {volume} {2}},\ \bibinfo {pages} {994} (\bibinfo
  {year} {2015})}\BibitemShut {NoStop}%
\bibitem [{\citenamefont {Cirac}\ \emph {et~al.}(1997)\citenamefont {Cirac},
  \citenamefont {Zoller}, \citenamefont {Kimble},\ and\ \citenamefont
  {Mabuchi}}]{cirac1997}%
  \BibitemOpen
  \bibfield  {author} {\bibinfo {author} {\bibfnamefont {J.~I.}\ \bibnamefont
  {Cirac}}, \bibinfo {author} {\bibfnamefont {P.}~\bibnamefont {Zoller}},
  \bibinfo {author} {\bibfnamefont {H.~J.}\ \bibnamefont {Kimble}},\ and\
  \bibinfo {author} {\bibfnamefont {H.}~\bibnamefont {Mabuchi}},\ }\href
  {https://doi.org/10.1103/PhysRevLett.78.3221} {\bibfield  {journal} {\bibinfo
   {journal} {Physical Review Letters}\ }\textbf {\bibinfo {volume} {78}},\
  \bibinfo {pages} {3221} (\bibinfo {year} {1997})}\BibitemShut {NoStop}%
\bibitem [{\citenamefont {Ritter}\ \emph {et~al.}(2012)\citenamefont {Ritter},
  \citenamefont {N{\"o}lleke}, \citenamefont {Hahn}, \citenamefont {Reiserer},
  \citenamefont {Neuzner}, \citenamefont {Uphoff}, \citenamefont {M{\"u}cke},
  \citenamefont {Figueroa}, \citenamefont {Bochmann},\ and\ \citenamefont
  {Rempe}}]{ritter2012}%
  \BibitemOpen
  \bibfield  {author} {\bibinfo {author} {\bibfnamefont {S.}~\bibnamefont
  {Ritter}}, \bibinfo {author} {\bibfnamefont {C.}~\bibnamefont {N{\"o}lleke}},
  \bibinfo {author} {\bibfnamefont {C.}~\bibnamefont {Hahn}}, \bibinfo {author}
  {\bibfnamefont {A.}~\bibnamefont {Reiserer}}, \bibinfo {author}
  {\bibfnamefont {A.}~\bibnamefont {Neuzner}}, \bibinfo {author} {\bibfnamefont
  {M.}~\bibnamefont {Uphoff}}, \bibinfo {author} {\bibfnamefont
  {M.}~\bibnamefont {M{\"u}cke}}, \bibinfo {author} {\bibfnamefont
  {E.}~\bibnamefont {Figueroa}}, \bibinfo {author} {\bibfnamefont
  {J.}~\bibnamefont {Bochmann}},\ and\ \bibinfo {author} {\bibfnamefont
  {G.}~\bibnamefont {Rempe}},\ }\href {https://doi.org/10.1038/nature11023}
  {\bibfield  {journal} {\bibinfo  {journal} {Nature}\ }\textbf {\bibinfo
  {volume} {484}},\ \bibinfo {pages} {195} (\bibinfo {year}
  {2012})}\BibitemShut {NoStop}%
\bibitem [{\citenamefont {Daiss}\ \emph {et~al.}(2021)\citenamefont {Daiss},
  \citenamefont {Langenfeld}, \citenamefont {Welte}, \citenamefont {Distante},
  \citenamefont {Thomas}, \citenamefont {Hartung}, \citenamefont {Morin},\ and\
  \citenamefont {Rempe}}]{daiss2021}%
  \BibitemOpen
  \bibfield  {author} {\bibinfo {author} {\bibfnamefont {S.}~\bibnamefont
  {Daiss}}, \bibinfo {author} {\bibfnamefont {S.}~\bibnamefont {Langenfeld}},
  \bibinfo {author} {\bibfnamefont {S.}~\bibnamefont {Welte}}, \bibinfo
  {author} {\bibfnamefont {E.}~\bibnamefont {Distante}}, \bibinfo {author}
  {\bibfnamefont {P.}~\bibnamefont {Thomas}}, \bibinfo {author} {\bibfnamefont
  {L.}~\bibnamefont {Hartung}}, \bibinfo {author} {\bibfnamefont
  {O.}~\bibnamefont {Morin}},\ and\ \bibinfo {author} {\bibfnamefont
  {G.}~\bibnamefont {Rempe}},\ }\href {https://doi.org/10.1126/science.abe3150}
  {\bibfield  {journal} {\bibinfo  {journal} {Science}\ }\textbf {\bibinfo
  {volume} {371}},\ \bibinfo {pages} {614} (\bibinfo {year}
  {2021})}\BibitemShut {NoStop}%
\bibitem [{\citenamefont {Morrison}\ \emph {et~al.}(2026)\citenamefont
  {Morrison}, \citenamefont {Christen}, \citenamefont {Jiang}, \citenamefont
  {Hu}, \citenamefont {He}, \citenamefont {Suleymanzade},\ and\ \citenamefont
  {Ma}}]{atomcavitylink2026}%
  \BibitemOpen
  \bibfield  {author} {\bibinfo {author} {\bibfnamefont {N.}~\bibnamefont
  {Morrison}}, \bibinfo {author} {\bibfnamefont {I.}~\bibnamefont {Christen}},
  \bibinfo {author} {\bibfnamefont {R.}~\bibnamefont {Jiang}}, \bibinfo
  {author} {\bibfnamefont {M.}~\bibnamefont {Hu}}, \bibinfo {author}
  {\bibfnamefont {X.}~\bibnamefont {He}}, \bibinfo {author} {\bibfnamefont
  {A.}~\bibnamefont {Suleymanzade}},\ and\ \bibinfo {author} {\bibfnamefont
  {E.~Y.}\ \bibnamefont {Ma}},\ }\href@noop {} {\bibinfo {title}
  {atom-cavity-link-invdes: code and data for ``{I}nverse design of a
  nanophotonic atom--cavity interface for photonic entanglement links''}},\
  \bibinfo {howpublished}
  {\url{https://github.com/Ma-Lab-Cal/atom-cavity-link-invdes}} (\bibinfo
  {year} {2026})\BibitemShut {NoStop}%
\bibitem [{\citenamefont {Mahlau}\ \emph {et~al.}(2026)\citenamefont {Mahlau},
  \citenamefont {Schubert}, \citenamefont {Berg},\ and\ \citenamefont
  {Rosenhahn}}]{mahlau2026}%
  \BibitemOpen
  \bibfield  {author} {\bibinfo {author} {\bibfnamefont {Y.}~\bibnamefont
  {Mahlau}}, \bibinfo {author} {\bibfnamefont {F.}~\bibnamefont {Schubert}},
  \bibinfo {author} {\bibfnamefont {L.}~\bibnamefont {Berg}},\ and\ \bibinfo
  {author} {\bibfnamefont {B.}~\bibnamefont {Rosenhahn}},\ }\href
  {https://doi.org/10.21105/joss.08912} {\bibfield  {journal} {\bibinfo
  {journal} {Journal of Open Source Software}\ }\textbf {\bibinfo {volume}
  {11}},\ \bibinfo {pages} {8912} (\bibinfo {year} {2026})}\BibitemShut
  {NoStop}%
\end{thebibliography}%


%apsrev4-2.bst 2019-01-14 (MD) hand-edited version of apsrev4-1.bst
%Control: key (0)
%Control: author (72) initials jnrlst
%Control: editor formatted (1) identically to author
%Control: production of article title (-1) disabled
%Control: page (0) single
%Control: year (1) truncated
%Control: production of eprint (0) enabled
\begin{thebibliography}{14}%
\makeatletter
\providecommand \@ifxundefined [1]{%
 \@ifx{#1\undefined}
}%
\providecommand \@ifnum [1]{%
 \ifnum #1\expandafter \@firstoftwo
 \else \expandafter \@secondoftwo
 \fi
}%
\providecommand \@ifx [1]{%
 \ifx #1\expandafter \@firstoftwo
 \else \expandafter \@secondoftwo
 \fi
}%
\providecommand \natexlab [1]{#1}%
\providecommand \enquote  [1]{``#1''}%
\providecommand \bibnamefont  [1]{#1}%
\providecommand \bibfnamefont [1]{#1}%
\providecommand \citenamefont [1]{#1}%
\providecommand \href@noop [0]{\@secondoftwo}%
\providecommand \href [0]{\begingroup \@sanitize@url \@href}%
\providecommand \@href[1]{\@@startlink{#1}\@@href}%
\providecommand \@@href[1]{\endgroup#1\@@endlink}%
\providecommand \@sanitize@url [0]{\catcode `\\12\catcode `\$12\catcode
  `\&12\catcode `\#12\catcode `\^12\catcode `\_12\catcode `\%12\relax}%
\providecommand \@@startlink[1]{}%
\providecommand \@@endlink[0]{}%
\providecommand \url  [0]{\begingroup\@sanitize@url \@url }%
\providecommand \@url [1]{\endgroup\@href {#1}{\urlprefix }}%
\providecommand \urlprefix  [0]{URL }%
\providecommand \Eprint [0]{\href }%
\providecommand \doibase [0]{https://doi.org/}%
\providecommand \selectlanguage [0]{\@gobble}%
\providecommand \bibinfo  [0]{\@secondoftwo}%
\providecommand \bibfield  [0]{\@secondoftwo}%
\providecommand \translation [1]{[#1]}%
\providecommand \BibitemOpen [0]{}%
\providecommand \bibitemStop [0]{}%
\providecommand \bibitemNoStop [0]{.\EOS\space}%
\providecommand \EOS [0]{\spacefactor3000\relax}%
\providecommand \BibitemShut  [1]{\csname bibitem#1\endcsname}%
\let\auto@bib@innerbib\@empty
%</preamble>
\bibitem [{\citenamefont {Taflove}\ and\ \citenamefont
  {Hagness}(2005)}]{taflove2005}%
  \BibitemOpen
  \bibfield  {author} {\bibinfo {author} {\bibfnamefont {A.}~\bibnamefont
  {Taflove}}\ and\ \bibinfo {author} {\bibfnamefont {S.~C.}\ \bibnamefont
  {Hagness}},\ }\href@noop {} {\emph {\bibinfo {title} {Computational
  Electrodynamics: The Finite-Difference Time-Domain Method}}},\ \bibinfo
  {edition} {3rd}\ ed.\ (\bibinfo  {publisher} {Artech House},\ \bibinfo
  {address} {Norwood, MA},\ \bibinfo {year} {2005})\BibitemShut {NoStop}%
\bibitem [{\citenamefont {Mahlau}\ \emph {et~al.}(2026)\citenamefont {Mahlau},
  \citenamefont {Schubert}, \citenamefont {Berg},\ and\ \citenamefont
  {Rosenhahn}}]{mahlau2026}%
  \BibitemOpen
  \bibfield  {author} {\bibinfo {author} {\bibfnamefont {Y.}~\bibnamefont
  {Mahlau}}, \bibinfo {author} {\bibfnamefont {F.}~\bibnamefont {Schubert}},
  \bibinfo {author} {\bibfnamefont {L.}~\bibnamefont {Berg}},\ and\ \bibinfo
  {author} {\bibfnamefont {B.}~\bibnamefont {Rosenhahn}},\ }\href
  {https://doi.org/10.21105/joss.08912} {\bibfield  {journal} {\bibinfo
  {journal} {Journal of Open Source Software}\ }\textbf {\bibinfo {volume}
  {11}},\ \bibinfo {pages} {8912} (\bibinfo {year} {2026})}\BibitemShut
  {NoStop}%
\bibitem [{\citenamefont {Bradbury}\ \emph {et~al.}(2018)\citenamefont
  {Bradbury}, \citenamefont {Frostig}, \citenamefont {Hawkins}, \citenamefont
  {Johnson}, \citenamefont {Leary}, \citenamefont {Maclaurin}, \citenamefont
  {Necula}, \citenamefont {Paszke}, \citenamefont {VanderPlas}, \citenamefont
  {Wanderman-Milne},\ and\ \citenamefont {Zhang}}]{jax2018}%
  \BibitemOpen
  \bibfield  {author} {\bibinfo {author} {\bibfnamefont {J.}~\bibnamefont
  {Bradbury}}, \bibinfo {author} {\bibfnamefont {R.}~\bibnamefont {Frostig}},
  \bibinfo {author} {\bibfnamefont {P.}~\bibnamefont {Hawkins}}, \bibinfo
  {author} {\bibfnamefont {M.~J.}\ \bibnamefont {Johnson}}, \bibinfo {author}
  {\bibfnamefont {C.}~\bibnamefont {Leary}}, \bibinfo {author} {\bibfnamefont
  {D.}~\bibnamefont {Maclaurin}}, \bibinfo {author} {\bibfnamefont
  {G.}~\bibnamefont {Necula}}, \bibinfo {author} {\bibfnamefont
  {A.}~\bibnamefont {Paszke}}, \bibinfo {author} {\bibfnamefont
  {J.}~\bibnamefont {VanderPlas}}, \bibinfo {author} {\bibfnamefont
  {S.}~\bibnamefont {Wanderman-Milne}},\ and\ \bibinfo {author} {\bibfnamefont
  {Q.}~\bibnamefont {Zhang}},\ }\href@noop {} {\bibinfo {title} {{JAX}:
  composable transformations of {Python+NumPy} programs}},\ \bibinfo
  {howpublished} {\url{http://github.com/jax-ml/jax}} (\bibinfo {year}
  {2018})\BibitemShut {NoStop}%
\bibitem [{\citenamefont {Paszke}\ \emph {et~al.}(2019)\citenamefont {Paszke},
  \citenamefont {Gross}, \citenamefont {Massa}, \citenamefont {Lerer},
  \citenamefont {Bradbury}, \citenamefont {Chanan}, \citenamefont {Killeen},
  \citenamefont {Lin}, \citenamefont {Gimelshein}, \citenamefont {Antiga} \emph
  {et~al.}}]{paszke2019}%
  \BibitemOpen
  \bibfield  {author} {\bibinfo {author} {\bibfnamefont {A.}~\bibnamefont
  {Paszke}}, \bibinfo {author} {\bibfnamefont {S.}~\bibnamefont {Gross}},
  \bibinfo {author} {\bibfnamefont {F.}~\bibnamefont {Massa}}, \bibinfo
  {author} {\bibfnamefont {A.}~\bibnamefont {Lerer}}, \bibinfo {author}
  {\bibfnamefont {J.}~\bibnamefont {Bradbury}}, \bibinfo {author}
  {\bibfnamefont {G.}~\bibnamefont {Chanan}}, \bibinfo {author} {\bibfnamefont
  {T.}~\bibnamefont {Killeen}}, \bibinfo {author} {\bibfnamefont
  {Z.}~\bibnamefont {Lin}}, \bibinfo {author} {\bibfnamefont {N.}~\bibnamefont
  {Gimelshein}}, \bibinfo {author} {\bibfnamefont {L.}~\bibnamefont {Antiga}},
  \emph {et~al.},\ }in\ \href@noop {} {\emph {\bibinfo {booktitle} {Advances in
  Neural Information Processing Systems}}},\ Vol.~\bibinfo {volume} {32}\
  (\bibinfo {year} {2019})\BibitemShut {NoStop}%
\bibitem [{\citenamefont {Griewank}\ and\ \citenamefont
  {Walther}(2000)}]{griewank2000}%
  \BibitemOpen
  \bibfield  {author} {\bibinfo {author} {\bibfnamefont {A.}~\bibnamefont
  {Griewank}}\ and\ \bibinfo {author} {\bibfnamefont {A.}~\bibnamefont
  {Walther}},\ }\href@noop {} {\bibfield  {journal} {\bibinfo  {journal} {ACM
  Transactions on Mathematical Software}\ }\textbf {\bibinfo {volume} {26}},\
  \bibinfo {pages} {19} (\bibinfo {year} {2000})}\BibitemShut {NoStop}%
\bibitem [{\citenamefont {Hua}\ and\ \citenamefont {Sarkar}(1990)}]{hua1990}%
  \BibitemOpen
  \bibfield  {author} {\bibinfo {author} {\bibfnamefont {Y.}~\bibnamefont
  {Hua}}\ and\ \bibinfo {author} {\bibfnamefont {T.~K.}\ \bibnamefont
  {Sarkar}},\ }\href@noop {} {\bibfield  {journal} {\bibinfo  {journal} {IEEE
  Transactions on Acoustics, Speech, and Signal Processing}\ }\textbf {\bibinfo
  {volume} {38}},\ \bibinfo {pages} {814} (\bibinfo {year} {1990})}\BibitemShut
  {NoStop}%
\bibitem [{\citenamefont {Tiecke}\ \emph {et~al.}(2014)\citenamefont {Tiecke},
  \citenamefont {Thompson}, \citenamefont {de~Leon}, \citenamefont {Liu},
  \citenamefont {Vuleti{\'c}},\ and\ \citenamefont {Lukin}}]{tiecke2014}%
  \BibitemOpen
  \bibfield  {author} {\bibinfo {author} {\bibfnamefont {T.~G.}\ \bibnamefont
  {Tiecke}}, \bibinfo {author} {\bibfnamefont {J.~D.}\ \bibnamefont
  {Thompson}}, \bibinfo {author} {\bibfnamefont {N.~P.}\ \bibnamefont
  {de~Leon}}, \bibinfo {author} {\bibfnamefont {L.~R.}\ \bibnamefont {Liu}},
  \bibinfo {author} {\bibfnamefont {V.}~\bibnamefont {Vuleti{\'c}}},\ and\
  \bibinfo {author} {\bibfnamefont {M.~D.}\ \bibnamefont {Lukin}},\ }\href@noop
  {} {\bibfield  {journal} {\bibinfo  {journal} {Nature}\ }\textbf {\bibinfo
  {volume} {508}},\ \bibinfo {pages} {241} (\bibinfo {year}
  {2014})}\BibitemShut {NoStop}%
\bibitem [{\citenamefont {Samutpraphoot}\ \emph {et~al.}(2020)\citenamefont
  {Samutpraphoot}, \citenamefont {{\DJ}or{\dj}evi{\'c}}, \citenamefont {Ocola},
  \citenamefont {Bernien}, \citenamefont {Senko}, \citenamefont {Vuleti{\'c}},\
  and\ \citenamefont {Lukin}}]{samutpraphoot2020}%
  \BibitemOpen
  \bibfield  {author} {\bibinfo {author} {\bibfnamefont {P.}~\bibnamefont
  {Samutpraphoot}}, \bibinfo {author} {\bibfnamefont {T.}~\bibnamefont
  {{\DJ}or{\dj}evi{\'c}}}, \bibinfo {author} {\bibfnamefont {P.~L.}\
  \bibnamefont {Ocola}}, \bibinfo {author} {\bibfnamefont {H.}~\bibnamefont
  {Bernien}}, \bibinfo {author} {\bibfnamefont {C.}~\bibnamefont {Senko}},
  \bibinfo {author} {\bibfnamefont {V.}~\bibnamefont {Vuleti{\'c}}},\ and\
  \bibinfo {author} {\bibfnamefont {M.~D.}\ \bibnamefont {Lukin}},\ }\href@noop
  {} {\bibfield  {journal} {\bibinfo  {journal} {Physical Review Letters}\
  }\textbf {\bibinfo {volume} {124}},\ \bibinfo {pages} {063602} (\bibinfo
  {year} {2020})}\BibitemShut {NoStop}%
\bibitem [{\citenamefont {Hood}\ \emph {et~al.}(2016)\citenamefont {Hood},
  \citenamefont {Goban}, \citenamefont {Asenjo-Garcia}, \citenamefont {Lu},
  \citenamefont {Yu}, \citenamefont {Chang},\ and\ \citenamefont
  {Kimble}}]{hood2016}%
  \BibitemOpen
  \bibfield  {author} {\bibinfo {author} {\bibfnamefont {J.~D.}\ \bibnamefont
  {Hood}}, \bibinfo {author} {\bibfnamefont {A.}~\bibnamefont {Goban}},
  \bibinfo {author} {\bibfnamefont {A.}~\bibnamefont {Asenjo-Garcia}}, \bibinfo
  {author} {\bibfnamefont {M.}~\bibnamefont {Lu}}, \bibinfo {author}
  {\bibfnamefont {S.-P.}\ \bibnamefont {Yu}}, \bibinfo {author} {\bibfnamefont
  {D.~E.}\ \bibnamefont {Chang}},\ and\ \bibinfo {author} {\bibfnamefont
  {H.~J.}\ \bibnamefont {Kimble}},\ }\href
  {https://doi.org/10.1073/pnas.1603788113} {\bibfield  {journal} {\bibinfo
  {journal} {Proceedings of the National Academy of Sciences}\ }\textbf
  {\bibinfo {volume} {113}},\ \bibinfo {pages} {10507} (\bibinfo {year}
  {2016})}\BibitemShut {NoStop}%
\bibitem [{\citenamefont {Barrett}\ and\ \citenamefont
  {Kok}(2005)}]{barrett2005}%
  \BibitemOpen
  \bibfield  {author} {\bibinfo {author} {\bibfnamefont {S.~D.}\ \bibnamefont
  {Barrett}}\ and\ \bibinfo {author} {\bibfnamefont {P.}~\bibnamefont {Kok}},\
  }\href@noop {} {\bibfield  {journal} {\bibinfo  {journal} {Physical Review
  A}\ }\textbf {\bibinfo {volume} {71}},\ \bibinfo {pages} {060310} (\bibinfo
  {year} {2005})}\BibitemShut {NoStop}%
\bibitem [{\citenamefont {Steck}(2001)}]{steck2001}%
  \BibitemOpen
  \bibfield  {author} {\bibinfo {author} {\bibfnamefont {D.~A.}\ \bibnamefont
  {Steck}},\ }\href@noop {} {\bibinfo {title} {Rubidium 87 {D} line data}}
  (\bibinfo {year} {2001}),\ \bibinfo {note} {available online at
  http://steck.us/alkalidata}\BibitemShut {NoStop}%
\bibitem [{\citenamefont {van Leent}\ \emph {et~al.}(2022)\citenamefont {van
  Leent}, \citenamefont {Bock}, \citenamefont {Fertig}, \citenamefont
  {Garthoff}, \citenamefont {Eppelt}, \citenamefont {Zhou}, \citenamefont
  {Malik}, \citenamefont {Seubert}, \citenamefont {Bauer}, \citenamefont
  {Rosenfeld}, \citenamefont {Zhang}, \citenamefont {Becher},\ and\
  \citenamefont {Weinfurter}}]{vanleent2022}%
  \BibitemOpen
  \bibfield  {author} {\bibinfo {author} {\bibfnamefont {T.}~\bibnamefont {van
  Leent}}, \bibinfo {author} {\bibfnamefont {M.}~\bibnamefont {Bock}}, \bibinfo
  {author} {\bibfnamefont {F.}~\bibnamefont {Fertig}}, \bibinfo {author}
  {\bibfnamefont {R.}~\bibnamefont {Garthoff}}, \bibinfo {author}
  {\bibfnamefont {S.}~\bibnamefont {Eppelt}}, \bibinfo {author} {\bibfnamefont
  {Y.}~\bibnamefont {Zhou}}, \bibinfo {author} {\bibfnamefont {P.}~\bibnamefont
  {Malik}}, \bibinfo {author} {\bibfnamefont {M.}~\bibnamefont {Seubert}},
  \bibinfo {author} {\bibfnamefont {T.}~\bibnamefont {Bauer}}, \bibinfo
  {author} {\bibfnamefont {W.}~\bibnamefont {Rosenfeld}}, \bibinfo {author}
  {\bibfnamefont {W.}~\bibnamefont {Zhang}}, \bibinfo {author} {\bibfnamefont
  {C.}~\bibnamefont {Becher}},\ and\ \bibinfo {author} {\bibfnamefont
  {H.}~\bibnamefont {Weinfurter}},\ }\href@noop {} {\bibfield  {journal}
  {\bibinfo  {journal} {Nature}\ }\textbf {\bibinfo {volume} {607}},\ \bibinfo
  {pages} {69} (\bibinfo {year} {2022})}\BibitemShut {NoStop}%
\bibitem [{\citenamefont {Kim}\ \emph {et~al.}(2019)\citenamefont {Kim},
  \citenamefont {Chang}, \citenamefont {Fields}, \citenamefont {Chen},\ and\
  \citenamefont {Hung}}]{kim2019}%
  \BibitemOpen
  \bibfield  {author} {\bibinfo {author} {\bibfnamefont {M.~E.}\ \bibnamefont
  {Kim}}, \bibinfo {author} {\bibfnamefont {T.-H.}\ \bibnamefont {Chang}},
  \bibinfo {author} {\bibfnamefont {B.~M.}\ \bibnamefont {Fields}}, \bibinfo
  {author} {\bibfnamefont {C.-A.}\ \bibnamefont {Chen}},\ and\ \bibinfo
  {author} {\bibfnamefont {C.-L.}\ \bibnamefont {Hung}},\ }\href
  {https://doi.org/10.1038/s41467-019-09635-7} {\bibfield  {journal} {\bibinfo
  {journal} {Nature Communications}\ }\textbf {\bibinfo {volume} {10}},\
  \bibinfo {pages} {1647} (\bibinfo {year} {2019})}\BibitemShut {NoStop}%
\bibitem [{\citenamefont {Derevianko}\ \emph {et~al.}(1999)\citenamefont
  {Derevianko}, \citenamefont {Johnson}, \citenamefont {Safronova},\ and\
  \citenamefont {Babb}}]{derevianko1999}%
  \BibitemOpen
  \bibfield  {author} {\bibinfo {author} {\bibfnamefont {A.}~\bibnamefont
  {Derevianko}}, \bibinfo {author} {\bibfnamefont {W.~R.}\ \bibnamefont
  {Johnson}}, \bibinfo {author} {\bibfnamefont {M.~S.}\ \bibnamefont
  {Safronova}},\ and\ \bibinfo {author} {\bibfnamefont {J.~F.}\ \bibnamefont
  {Babb}},\ }\href {https://doi.org/10.1103/PhysRevLett.82.3589} {\bibfield
  {journal} {\bibinfo  {journal} {Physical Review Letters}\ }\textbf {\bibinfo
  {volume} {82}},\ \bibinfo {pages} {3589} (\bibinfo {year}
  {1999})}\BibitemShut {NoStop}%
\end{thebibliography}%

\end{document}

\title{Inverse design of a nanophotonic atom--cavity interface for photonic entanglement links: supplemental document}

\author{Nathaniel Morrison}
\affiliation{Department of Physics, University of California, Berkeley, CA 94720, USA}
\author{Ian Christen}
\affiliation{Department of EECS, University of California, Berkeley, CA 94720, USA}
\author{Runjiu Jiang}
\affiliation{Department of Physics, University of California, Berkeley, CA 94720, USA}
\author{Makayla Hu}
\affiliation{Department of Engineering Science, University of California, Berkeley, CA 94720, USA}
\author{Xujia He}
\affiliation{Department of Physics, University of California, Berkeley, CA 94720, USA}
\author{Aziza Suleymanzade}
\affiliation{Department of Physics, University of California, Berkeley, CA 94720, USA}
\author{Eric Y. Ma}
\email{eric.y.ma@berkeley.edu}
\affiliation{Department of Physics, University of California, Berkeley, CA 94720, USA}
\affiliation{Department of EECS, University of California, Berkeley, CA 94720, USA}
\affiliation{Lawrence Berkeley National Laboratory, Berkeley, CA 94720, USA}

\begin{abstract}
This document describes the geometry parametrization and the electromagnetic simulations, the photon amplitudes and the master-equation corrections, the evaluation and optimization of the objectives, the reduced model and the hand-tuned cavities, the etch-bias tolerance, the relation between the effective visibility and the heralded fidelity, the polarization of the excitation pulse, optimizations started from the uncut conventional cavity, and the sensitivity of the designs to the trap, to intrinsic loss, and to disorder. Equation and figure numbers without the prefix ``S'' refer to the main text.
\end{abstract}

\maketitle

\section{Geometry and Electromagnetic Simulations}

Each cell of the nanobeam is parametrized by its lattice constant and its two hole axes. The beam half-width is described by Gaussian radial basis functions, with one function per cell and additional functions near the cavity center, and sigmoid functions map the variables to their physical ranges. Softplus penalties keep the hole axes, the gaps between holes, and the rails between the holes and the beam edges at or above 80~nm, evaluated on the layout, and weak smoothness terms act on the lattice-constant and width profiles.

We use a refractive index of 1.999 for SiN and simulate the fields with the differentiable finite-difference time-domain (FDTD) solver fdtdx~\cite{taflove2005,mahlau2026,jax2018}. The objective is evaluated in PyTorch~\cite{paszke2019}, and its gradients are obtained by reverse-mode differentiation with checkpointing~\cite{griewank2000}. Two mirror symmetries reduce the cavity domain to one quarter of the device, which is discretized on a $32\times32\times15$-nm grid of $751\times47\times93$ cells. Smoothed material boundaries make the permittivity differentiable with respect to the geometry.

A ring-down simulation gives the resonance frequency and $Q$ through a matrix-pencil fit~\cite{hua1990}. When the resonance drifts by more than 0.01~nm from the D2 line, the hole pattern is rescaled and the ring-down is repeated. A second, differentiable simulation gives the mode, the coupling $g(\mathbf r)$ normalized to one photon, and the total and output-waveguide decay rates from the Fourier components of the fields at the resonance. The waveguide fraction $\beta$ is the fraction of the decay into the guided mode of the output waveguide. The scales of these estimates are set once, against a ring-down of the uncut conventional cavity of Section~\ref{sec:reduced}.

\section{Photon Amplitudes and Coincidence Counts}
\label{sec:amp}

The thermal cloud is sampled at positions $i$ with weights $w_i$. At each position, the normalized single-excitation photon amplitude is
\begin{equation}
\begin{aligned}
f_i(t)&\propto e^{s_+t}-e^{s_-t},\qquad t\geq0,\\
s_\pm&=-\frac{\kappa+\gamma}{4}
\pm\sqrt{\left(\frac{\kappa-\gamma}{4}\right)^2-g_i^2},
\end{aligned}
\label{eq:amp}
\end{equation}
where $t$ is measured from the pulse peak. Because the detectors record only after the gate, we set $f_i(t)=0$ for $t<t_g$. For two emitters, the coincidence density of distinguishable photons and the interference term are given by
\begin{equation}
\begin{aligned}
P_{ij}(\tau)&=\int |f_i(t)|^2|f_j(t-\tau)|^2\,dt,\\
H_{ij}(\tau)&=\mathrm{Re}\int f_i(t)f_j^*(t)
f_i^*(t-\tau)f_j(t-\tau)\,dt.
\end{aligned}
\label{eq:PH}
\end{equation}
For identical amplitudes, $H_{ii}=P_{ii}$, and the variation over the cloud reduces the window-integrated overlap. The finite pulse adds emission during the pulse, re-excitation, and multi-photon emission. These effects are included through a correction to $P_{ij}$ and $H_{ij}$ that is computed from the master equation of a two-level atom and the cavity mode driven by the Gaussian pulse and tabulated in $C$ and $\kappa$.

The re-excitation fraction $q$ is obtained from the same master equation as the fraction of detected photons after the gate for which the detection is not the only quantum jump of the attempt, in any channel. The survival probability $s$ is obtained from the master equation of an atom prepared in $|F=1,m_F=1\rangle$, with the six levels that $\sigma^{+}$ light connects to it ($|F=1,m_F=1\rangle$, $|F=2,m_F=1\rangle$, $|F=2,m_F=2\rangle$, $|F'=2,m_{F'}=2\rangle$, $|F'=3,m_{F'}=2\rangle$, and $|F'=3,m_{F'}=3\rangle$), the D2 line strengths, and the cavity coupling of each $\sigma^{+}$ transition. Free-space decay is included in all three polarization channels; for example, $|F'=2,m_{F'}=2\rangle$ decays to $|F=1,m_F=1\rangle$, $|F=2,m_F=2\rangle$, and $|F=2,m_F=1\rangle$ with branching ratios 1/2, 1/3, and 1/6. The $\pi$ decay to $|F=2,m_F=2\rangle$ is not enhanced by the cavity and transfers the atom to the bright state. Both quantities are tabulated in $C$ and $\kappa$.

\section{Objective Evaluation and Optimization}
\label{sec:opt}

The $2^{15}$ Sobol samples of the cloud are binned into 75 bins in $\ln C$ with linear weights (Section~\ref{sec:sens} tests both). Because the photon amplitudes are sums of exponentials, the time integrals in Eq.~(3) are analytic. The window $\Tw^*$ is found by scanning and bisection. When the visibility constraint sets the window, its derivative is
\begin{equation}
\frac{d\Tw^*}{d\theta}
=-\frac{\partial_\theta\Vbar}{\partial_{\Tw}\Vbar}.
\label{eq:dTw}
\end{equation}
The loss is $-\ln R$ plus fabrication and resonance-detuning penalties. If no window is feasible, the rate term is replaced by $20+100[\Vth-\Vbar_{\max}]$, where $\Vbar_{\max}$ is the highest visibility at any window; this term raises the visibility ceiling. For designs D--F, the rate sets the window of Eq.~(6), with
\begin{equation}
\frac{dT_r^*}{d\theta}
=-\frac{\partial_\theta\Rpair}{\partial_{\Tw}\Rpair},
\label{eq:dTr}
\end{equation}
and the loss is $\ln(1-\Vbar_R)$ plus the same penalties. If even the 30-ns window does not reach $R_0$, the visibility term is replaced by $20+10\ln[R_0/\Rpair(30~\mathrm{ns})]$.

The geometry is updated with a limited-memory BFGS method with a line search and a trust radius, and a step is accepted only if it lowers the loss. We run each optimization until convergence. Other settings are provided with the code. The trade-off curves in Figs.~2(c) and 3(c) sweep the window from 0 to 30~ns and take, at each rate, the highest visibility among the windows that reach it.

\section{Reduced Model and Hand-Tuned Cavities}
\label{sec:reduced}

\textit{Per-atom errors.} In the bad-cavity regime, an atom with cooperativity $C$ emits an exponential photon at the rate $\Gamma=\gamma(1+C)$. During the pulse, the atom is excited with probability $\sin^2[\theta(t)/2]$, where $\theta(t)=\pi\Phi(t/\sigma)$ is the pulse area accumulated so far, $\Phi$ is the standard normal distribution function, and $\sigma=\tau_p/(2\sqrt{\ln2})$. After an emission, the remaining area excites the atom again with probability $\cos^2(\theta/2)$. To first order in $\Gamma\sigma$, both per-atom errors grow linearly with $C$:
\begin{equation}
\begin{aligned}
q&\simeq\frac{\Gamma}{4}\int\sin^2\theta(t)\,dt=j_q\gamma\tau_p(1+C),\\
1-s&\simeq s_0+s_1C,
\end{aligned}
\label{eq:errors}
\end{equation}
with $j_q=0.219$ for a Gaussian $\pi$ pulse. The loss $1-s$ from the other qubit state follows from first-order perturbation theory in the drive, for the off-resonant excitation of $|F'=2,m_{F'}=2\rangle$, 6.57~GHz above the carrier, and the transfer to $|F=2,m_F=1\rangle$, with the excited state decaying at the rate $\gamma(1+2C/3)$. At $\tau_p=120$~ps, $s_0=6.0\times10^{-4}$ and $s_1=0.9\times10^{-4}$.

\begin{figure*}[t]
\centering
\includegraphics[width=\textwidth]{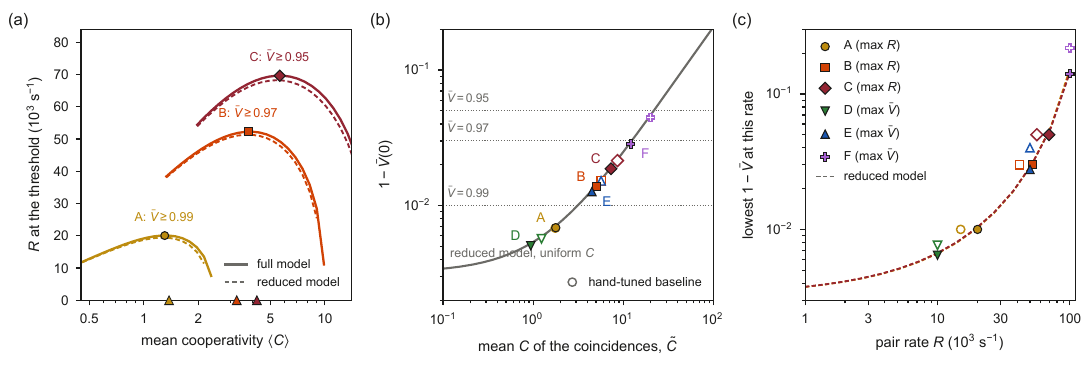}
\caption{\label{fig:rule}Reduced model and designs. (a)~Pair rate at each design's threshold when its cooperativity is scaled over the cloud ($C\to\lambda C$, with $\beta$, $\kappa$, and the shape of the distribution fixed), from the full model (solid) and the reduced model (dashed), versus the scaled mean cooperativity. Markers show the designs, and triangles show $C^{*}$ of Eq.~(\ref{eq:cstar}) for each threshold. (b)~Visibility ceiling of the designs (filled markers) and of their hand-tuned baselines (open markers) from the full model versus the mean cooperativity of the atoms that produce the coincidences, together with the reduced model for a cloud at uniform $C$. Dotted lines show the three thresholds. (c)~Lowest $1-\Vbar$ at a fixed pair rate from the reduced model, choosing the best cooperativity scale for the distribution shapes of A, B, and C (dashed), and the designs (filled) and their hand-tuned baselines (open) at the design targets: A--C at their thresholds and D--F at their rates.}
\end{figure*}

\textit{Visibility.} Because $\Vbar(0)$ is set by $c_ic_j$, the visibility ceiling falls linearly with the cooperativity,
\begin{equation}
\Vbar(0)\simeq1-e_0-e_1\tilde C,
\label{eq:ceiling}
\end{equation}
where $e_0=2(j_q\gamma\tau_p+s_0)=3.2\times10^{-3}$, $e_1=2(j_q\gamma\tau_p+s_1)=2.2\times10^{-3}$, and $\tilde C$ is the mean cooperativity of the atoms that produce the coincidences, which exceeds $\langle C\rangle$ because these atoms couple more strongly than the average. Equation~(\ref{eq:ceiling}) reproduces the ceilings of the full model [Fig.~\ref{fig:rule}(b)]: whatever its $Q$ and $\beta$, a cavity can reach $\Vbar=0.99$, 0.97, or 0.95 only if $\tilde C$ stays below 3.1, 12, or 21, respectively. A wider window adds the spread of photon shapes. In the bad-cavity limit, $f_i(t)\propto e^{-\Gamma_it/2}$, and with $\Gamma_s=\Gamma_i+\Gamma_j$, the window integrals of Eq.~(3) are
\begin{equation}
\begin{aligned}
\int_{-\Tw}^{\Tw}P_{ij}\,d\tau&=e^{-\Gamma_st_g}\left[1-\frac{\Gamma_ie^{-\Gamma_j\Tw}+\Gamma_je^{-\Gamma_i\Tw}}{\Gamma_s}\right],\\
\int_{-\Tw}^{\Tw}H_{ij}\,d\tau&=e^{-\Gamma_st_g}\,\frac{4\Gamma_i\Gamma_j}{\Gamma_s^2}\left[1-e^{-\Gamma_s\Tw/2}\right],
\end{aligned}
\label{eq:pairs}
\end{equation}
which, together with Eqs.~(3), (4), and (\ref{eq:errors}), define the reduced model. For $\Gamma_{i,j}=\bar\Gamma(1\pm\delta)$, a pair loses a fraction $\delta^2\phi(\bar\Gamma\Tw)$ of its overlap, with $\phi(x)=1-xe^{-x}(1+x/2)/(1-e^{-x})\simeq x^2/6$, and averaging over the cloud gives
\begin{equation}
1-\Vbar(\Tw)\simeq e_0+e_1\tilde C+\frac{\sigma_C^2}{2(1+\langle C\rangle)^2}\,\phi(\bar\Gamma\Tw).
\label{eq:budget}
\end{equation}

\textit{Optimal cooperativity.} The rate grows as $R\propto(\beta\eta_{\mathrm{fib}}u)^2e^{-2\bar\Gamma t_g}(1-e^{-\bar\Gamma\Tw})$, with $u=\langle C\rangle/(1+\langle C\rangle)$. At a threshold, the window can grow only as the square root of the visibility left after the per-atom errors, $B=1-\Vth-e_0-e_1\tilde C$, so that $R\propto u\sqrt{B}\,e^{-2\bar\Gamma t_g}$ for small windows. Raising $C$ improves the collection $u$, but it uses up $B$ and shortens the photon, so that more of it is lost before the gate. For a narrow distribution, $\tilde C\simeq\langle C\rangle$, and the rate is largest at the cooperativity $C^{*}$ that satisfies
\begin{equation}
\frac{1}{C^{*}(1+C^{*})}=\frac{e_1}{2(1-\Vth-e_0-e_1C^{*})}+2\gamma t_g.
\label{eq:cstar}
\end{equation}
Here $\beta$ cancels, and $C^{*}=1.38$, 3.26, and 4.21 for $\Vth=0.99$, 0.97, and 0.95. A later gate lowers the optimum, for example to $C^{*}=1.35$, 2.98, and 3.66 at $t_g=400$~ps, and each further 50~ps of delay discards about 0.6\%--3.9\% of the pairs of the designs. At finite windows, the saturating window gain raises the optimum, whereas the weighting $\tilde C>\langle C\rangle$ lowers it; both are kept when the reduced model is evaluated numerically on a given cloud. On the trade-off front, the highest visibility at a rate $R_0$ is the threshold at which $R_0$ is the highest rate, so that the same optimum applies to D--F at the visibility that each reaches.

\textit{Hand-tuned cavities.} The optimum is of order one at high visibility, far below the cooperativity of a conventional high-$Q$ cavity, and the simplest way to lower it is to over-couple the cavity to the waveguide. We take a conventional nanobeam cavity, with 66 periods of 149-nm circular holes and a tapered lattice constant about the defect and the output mirror, and remove $n=1$--11 periods from the output end of its front mirror, leaving the rest unchanged. Each removed period raises $\kappa$ by a factor of 1.4--1.6, so that $\langle C\rangle$ falls from 24 to 0.4, whereas $\beta$ stays at 0.97 and the shape of the cooperativity distribution does not change. Each cut is rescaled onto the D2 line and evaluated once with the full model. For each target, we use the cut that performs best at that target: $n=8$ for A, $n=9$ for D, $n=5$ for B and E, $n=4$ for C, and $n=2$ for F. At every target, the best cut lies inside the family.

\textit{Comparison with the designs.} Evaluated on each design's own cloud with no fitted constants, the reduced model places the optimal $\langle C\rangle$ within 4\% of A--C and of the full-model optima of D--F (Table~\ref{tab:rule}), although the window of F ($\bar\Gamma\Tw\approx5$) lies far outside the small-window limit of Eq.~(\ref{eq:cstar}). When each design's cooperativity is scaled with its distribution shape, $\beta$, and $\kappa$ fixed, the full model peaks within 2\% of A--C [Fig.~\ref{fig:rule}(a)] and 4\%--6\% above D--F, where $\Vbar$ rises by at most $1.4\times10^{-4}$, which confirms that the optimizations converged. The hand-tuned starts of A--C already lie within 16\% of this optimum, where the rate varies slowly. Compared with them, the higher $\beta$ of A--C accounts for 4\%--5\% of the rate, matching the mean cooperativity changes it by less than 1\%, and the narrower spread of $C$ accounts for the rest. The fronts of the reduced model for the distribution shapes of A--C, which use no information from D--F, also reproduce the visibilities of D--F [Fig.~\ref{fig:rule}(c)].

\textit{Global parameters.} To separate the shape of the designs from a re-optimization of the conventional cavity, we also optimize only six global parameters of the start of A, under the objective of A and with the same optimizer: a common scale of the lattice constants and hole axes, which keeps the resonance on the D2 line, the size and the ellipticity of all holes, the depth of the lattice-constant taper, the width of the patterned beam, and the size of the first hole on the waveguide side, a continuous version of the cut. The optimization converges after 30 iterations at $R=1.70\times10^{4}$~s$^{-1}$, 14\% above the start, against 34\% for A. It narrows the beam by 75~nm, above which $C$ decays more slowly, over 81~nm, and $\sigma_C/\langle C\rangle$ falls to 0.74, but $\beta$ falls to 0.964, whereas A reaches 0.69 and 0.989 by shaping each cell.

\begin{table}[t]
\caption{\label{tab:rule}Reduced model compared with the designs.$^{a}$}
\centering
\setlength{\tabcolsep}{1.4pt}
\small
\begin{tabular}{lccccccc}
\toprule
 & $\Vth$ & $\langle C\rangle$ & $C^{*}$ & red. & full & $\Vbar_{\max}$ & $R$ \\
\midrule
$n=8$ & 0.99 & 1.19 & -- & 1.17 & 1.21 & 0.9932/0.9930 & 15.0/14.5 \\
A & 0.99 & 1.30 & 1.38 & 1.28 & 1.31 & 0.9931/0.9929 & 20.1/19.4 \\
$n=5$ & 0.97 & 4.06 & -- & 3.51 & 3.60 & 0.9848/0.9845 & 41.6/40.8 \\
B & 0.97 & 3.81 & 3.26 & 3.77 & 3.86 & 0.9862/0.9859 & 52.3/51.3 \\
$n=4$ & 0.95 & 6.29 & -- & 5.11 & 5.27 & 0.9785/0.9781 & 56.4/55.0 \\
C & 0.95 & 5.64 & 4.21 & 5.45 & 5.64 & 0.9813/0.9809 & 69.6/68.2 \\
\midrule
 & $R_0$ & $\langle C\rangle$ & $C^{*}$ & red. & full & $\Vbar_{\max}$ & $\Vbar$ \\
\midrule
$n=9$ & $10^{4}$ & 0.82 & -- & 0.84 & 0.84 & 0.9943/0.9941 & 0.9924/0.9921 \\
D & $10^{4}$ & 0.67 & 0.78 & 0.70 & 0.70 & 0.9950/0.9947 & 0.9936/0.9933 \\
$n=5$ & $5\times10^{4}$ & 4.06 & -- & 4.46 & 4.48 & 0.9848/0.9845 & 0.9600/0.9587 \\
E & $5\times10^{4}$ & 3.40 & 3.11 & 3.62 & 3.61 & 0.9873/0.9870 & 0.9723/0.9715 \\
$n=2$ & $10^{5}$ & 15.48 & -- & -- & 11.48 & 0.9553/0.9535 & 0.7815/-- \\
F & $10^{5}$ & 9.35 & 5.82 & 9.43 & 9.75 & 0.9715/0.9706 & 0.8590/0.8417 \\
\bottomrule
\end{tabular}
\par\vspace{3pt}
\begin{minipage}{\columnwidth}
\footnotesize $^{a}C^{*}$ from Eq.~(\ref{eq:cstar}), at $\Vth$ for A--C and at the visibility that each design reaches at $R_0$ for D--F. ``Red.'' and ``full'' are the mean cooperativities at which the reduced and the full model, respectively, give the highest rate at the threshold (A--C) or the highest visibility at $R_0$ (D--F) when the design's cooperativity is scaled with its distribution shape, $\beta$, and $\kappa$ fixed [Fig.~\ref{fig:rule}(a)]. $\Vbar_{\max}$, the rate $R$ at the threshold (in $10^{3}$~s$^{-1}$), and the visibility $\Vbar$ at $R_0$ are given for the full model/the reduced model on each design's own cloud; ``--'': the reduced model does not reach the rate. Rows $n$ give the same for the hand-tuned baseline of each design, at the design's target.
\end{minipage}
\end{table}

\section{Fabrication Bias}
\label{sec:fab}

The etch bias moves each hole edge outward and both beam edges inward by $b$, at a fixed thickness. For each biased structure, we repeat the ring-down and tweezer simulations, compute the mode of the biased output waveguide, and place the atom at the antinode of the biased mode. Each structure is evaluated at its own resonance, which represents ideal thermal tuning onto the atomic line~\cite{tiecke2014,samutpraphoot2020}. At zero bias, this procedure reproduces the optimization values of all six designs.

\begin{figure}[t]
\centering
\includegraphics[width=\columnwidth]{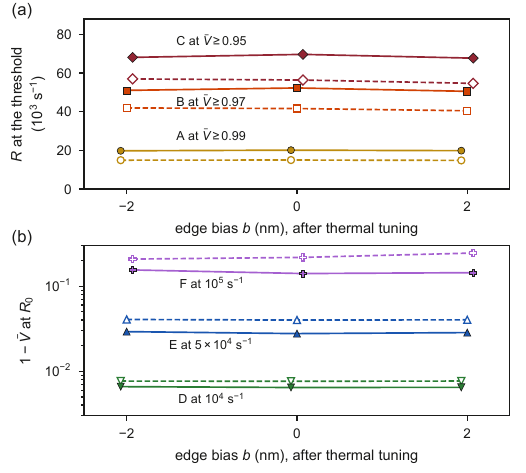}
\caption{\label{fig:fab}Etch-bias tolerance. (a)~Pair rate at the threshold of A--C and (b)~$1-\Vbar$ at the target rate of D--F for edge biases of $b=-2$, 0, and $+2$~nm (positive bias: over-etching), after thermal tuning onto the D2 line, for the designs (solid, filled markers) and their hand-tuned baselines (dashed, open markers).}
\end{figure}

A bias of $\pm2$~nm shifts the resonance of the designs by 2.7--3.7~nm, so that tuning is required. Laser heating red-shifts suspended SiN nanobeam cavities reversibly by 2--4~nm~\cite{tiecke2014,samutpraphoot2020}, which covers this range only for a resonance fabricated to the blue of the D2 line. The devices can therefore be fabricated in sets with slightly scaled hole patterns, from which one on the blue side of the line is heated onto it, and a low-power etch that thins the slab shifts a device to the blue after fabrication~\cite{hood2016}. Once tuned back onto the D2 line, A--C lose at most 3.3\% of their rate at the threshold, and D--F at most 0.015 of their visibility at the target rate (Fig.~\ref{fig:fab}), which suggests that inverse design has located robust maxima. The hand-tuned baselines change by similar amounts.

\section{Effective Visibility and Heralded Fidelity}
\label{sec:fid}

\textit{Relation.} In a two-click heralding link, such as the Barrett--Kok protocol~\cite{barrett2005}, each node emits one photon in the herald, and the two branches of the heralded state differ in which node emitted the photon detected at each time. For atoms at positions $i$ and $j$ and detection times $t_1$ and $t_2$, the branch amplitudes are $a=f_i(t_1)f_j(t_2)$ and $b=f_j(t_1)f_i(t_2)$, and the fidelity of the heralded state with the target Bell state is $|a+b|^2/[2(|a|^2+|b|^2)]$. A link that accepts a herald when $|t_1-t_2|\leq\Tw$ therefore reaches, averaged over the accepted heralds,
\begin{equation}
F_{ij}=\frac12\left[1+\frac{\iint 2\,\mathrm{Re}(ab^*)}{\iint(|a|^2+|b|^2)}\right]=\frac12\left[1+\frac{\int_{-\Tw}^{\Tw}H_{ij}\,d\tau}{\int_{-\Tw}^{\Tw}P_{ij}\,d\tau}\right],
\label{eq:F}
\end{equation}
with $P_{ij}$ and $H_{ij}$ of Eq.~(\ref{eq:PH}). Weighted with the detection probabilities $w_iw_j\eta_i\eta_j$ and averaged over the cloud, this gives $F=(1+V)/2$, where $V$ is the window-integrated Hong--Ou--Mandel visibility of the same photons. A herald whose attempt contains another quantum jump, a re-excitation in the bright round ($q$) or a jump of the atom in the other qubit state ($1-s$), carries a record of which node emitted, and its coherence vanishes. Multiplying the interference term by $c_ic_j=(1-q_i)s_i(1-q_j)s_j$ then gives $F=(1+\Vbar)/2$, with $\Vbar$ of Eqs.~(3) and (4). The relation holds in this form for two-click protocols, with either time-bin or photon-number encoding, in which the herald is a pair of detections whose which-path information is erased by the interference. It does not apply to single-click protocols, which herald on one detection.

\textit{Population errors.} $\Vbar$ does not contain errors that change which events are heralded. In the Barrett--Kok protocol, a photon scattered by the atom in the other qubit state and detected can herald falsely, for example when it replaces a lost photon of the other node, and an atom pumped into $|F=2,m_F=2\rangle$ during its dark round cannot emit in its bright round. We evaluate these errors with the Barrett--Kok model of the code, which uses the atom--cavity master equation for the bright atom, the six-level model of Section~\ref{sec:amp} for the dark atom, and fixed detection windows $[t_g,t_g+T]$ in each round instead of a delay window. It counts false heralds with fidelity zero and every event with a which-path record with fidelity 1/2, and for a test pair at $\tau_p=120$~ps its population formula lies $3\times10^{-4}$ below an exact two-node simulation. Both models take each atom at the same position in both rounds, the limit of zero delay between them.

\textit{Comparison.} Table~\ref{tab:bk} compares the two. At the 30-ns window, where both acceptance rules keep nearly all detections, $F$ agrees with $(1+\Vbar)/2$ to within $1.1\times10^{-3}$ for all six designs and their hand-tuned baselines. Removing the detected photons of the dark atom raises $F$ by $0.7$--$1.0\times10^{-3}$, and the remainder, of either sign, reflects the different bookkeeping of the which-path errors in the two models. At each design's target, a fixed detection window that keeps the same fraction of heralds as $\Tw^{*}$ keeps coincidences selects photon shapes less effectively than a delay window, and $F$ falls $1.8$--$5.5\times10^{-3}$ below $(1+\Vbar)/2$, of which $0.8$--$1.1\times10^{-3}$ are false heralds. Differences in $\Vbar$ below $10^{-3}$ are therefore not resolved as differences in fidelity. The gain of D, $1.2\times10^{-3}$ in $\Vbar$, is resolved: its fidelity at the target exceeds that of its baseline by $1.2\times10^{-3}$, or 19\% of the infidelity of the baseline.

\textit{Delay between rounds.} In a Barrett--Kok link, the atoms move between the two rounds, and the photon of each atom carries the phase $\theta(\mathbf r)=\mathbf k_L\cdot\mathbf r-\arg g(\mathbf r)$ of the excitation pulse and of the $\sigma^{+}$ coupling $g\propto E_x-iE_y$ at the atom. For an atom at $\mathbf r_1$ in the first round and at $\mathbf r_2$ in the second, the coherence of the heralded state factorizes into one correlation per node,
\begin{equation}
K(t_1,t_2)=\left\langle\sqrt{c_1c_2\eta_1\eta_2}\,e^{i(\theta_1-\theta_2)}f_1(t_1)f_2^{*}(t_2)\right\rangle,
\label{eq:K}
\end{equation}
where the index $k=1,2$ marks the values at $\mathbf r_k$, and $F=\frac12\left[1+\iint|K|^2\big/\iint n_1n_2\right]$, with $n_k(t)=\langle\eta_k|f_k(t)|^2\rangle$ and the integrals over the detection windows. For $\mathbf r_2=\mathbf r_1$, the phases cancel and $F$ takes its static value. We move the atoms of the cloud classically in the simulated tweezer potential, with Maxwell--Boltzmann velocities, take the pulse along $z$, and add the change of $F$ to $F$ of Table~\ref{tab:bk} (Table~\ref{tab:delay}). At 100~$\mu$K, an atom moves about 10~nm in 100~ns. A delay of 100~ns between the excitation pulses lowers $F$ by $7.7$--$9.0\times10^{-3}$ for the designs and by $8.8$--$9.8\times10^{-3}$ for their baselines, and a delay of 300~ns by 0.062--0.069 and 0.070--0.075. The change of $C$, the sign change of the cavity field across the nodes of the standing wave, and the phase of the pulse contribute comparable parts. At 15~$\mu$K, the losses are 11--16 times smaller, below $10^{-3}$ at 100~ns. The fidelity gain of D over its baseline grows to $2.7\times10^{-3}$ at a delay of 100~ns and $1.3\times10^{-2}$ at 300~ns, 17\% and 16\% of the infidelity of the baseline.

\begin{table}[t]
\caption{\label{tab:bk}Effective visibility and Barrett--Kok fidelity.$^{a}$}
\centering
\setlength{\tabcolsep}{3pt}
\small
\begin{tabular}{lcccccc}
\hline\hline
 & \multicolumn{3}{c}{target} & \multicolumn{3}{c}{30-ns window} \\
 & $\frac{1+\Vbar}{2}$ & $F$ & $F_{\ell=0}$ & $\frac{1+\Vbar}{2}$ & $F$ & $F_{\ell=0}$ \\
\hline
$n=8$ & 0.9950 & 0.9921 & 0.9932 & 0.9803 & 0.9812 & 0.9822 \\
A & 0.9950 & 0.9925 & 0.9935 & 0.9826 & 0.9834 & 0.9843 \\
$n=5$ & 0.9850 & 0.9791 & 0.9802 & 0.9399 & 0.9407 & 0.9415 \\
B & 0.9850 & 0.9803 & 0.9812 & 0.9498 & 0.9505 & 0.9513 \\
$n=4$ & 0.9750 & 0.9679 & 0.9689 & 0.9217 & 0.9217 & 0.9225 \\
C & 0.9750 & 0.9695 & 0.9704 & 0.9348 & 0.9349 & 0.9356 \\
$n=9$ & 0.9962 & 0.9938 & 0.9949 & 0.9872 & 0.9875 & 0.9885 \\
D & 0.9968 & 0.9950 & 0.9960 & 0.9922 & 0.9920 & 0.9930 \\
$n=5$ & 0.9800 & 0.9741 & 0.9751 & 0.9399 & 0.9407 & 0.9415 \\
E & 0.9861 & 0.9818 & 0.9827 & 0.9542 & 0.9551 & 0.9558 \\
$n=2$ & 0.8908 & 0.8890 & 0.8899 & 0.8839 & 0.8828 & 0.8837 \\
F & 0.9295 & 0.9265 & 0.9273 & 0.9115 & 0.9110 & 0.9117 \\
\hline\hline
\end{tabular}
\par\vspace{3pt}
\begin{minipage}{\columnwidth}
\footnotesize $^{a}$Barrett--Kok fidelity $F$ from the code's model (two rounds with an ideal spin flip, one detection per round, detection windows $[t_g,t_g+T]$), and $F_{\ell=0}$ the same without the detected photons of the dark atom. At the target, $T$ keeps the same fraction of heralds as $\Tw^{*}$ keeps coincidences. Rows $n$: the hand-tuned baseline of each design, at the design's target.
\end{minipage}
\end{table}

\begin{table}[t]
\caption{\label{tab:delay}Barrett--Kok fidelity with a delay between the rounds.$^{a}$}
\centering
\small
\begin{tabular}{lccc}
\hline\hline
 & \multicolumn{3}{c}{delay} \\
 & 0 & 100~ns & 300~ns \\
\hline
$n=8$ & 0.992 & 0.983 & 0.918 \\
A & 0.993 & 0.985 & 0.930 \\
$n=5$ & 0.979 & 0.970 & 0.909 \\
B & 0.980 & 0.972 & 0.918 \\
$n=4$ & 0.968 & 0.959 & 0.898 \\
C & 0.969 & 0.962 & 0.906 \\
$n=9$ & 0.994 & 0.984 & 0.918 \\
D & 0.995 & 0.987 & 0.931 \\
$n=5$ & 0.974 & 0.965 & 0.904 \\
E & 0.982 & 0.974 & 0.920 \\
$n=2$ & 0.889 & 0.879 & 0.818 \\
F & 0.927 & 0.917 & 0.858 \\
\hline\hline
\end{tabular}
\par\vspace{3pt}
\begin{minipage}{\columnwidth}
\footnotesize $^{a}$Barrett--Kok fidelity $F$ at the target of Table~\ref{tab:bk} for a delay between the two excitation pulses, at 100~$\mu$K, with the trap on between the rounds; with the trap off, the losses at 300~ns are 5--11\% larger. Rows $n$: the hand-tuned baseline of each design, at the design's target.
\end{minipage}
\end{table}

\section{Polarization of the Excitation Pulse}

The model assumes that the pulse drives only $\sigma^{+}$ transitions with respect to the quantization axis $z$, normal to the slab. If a circularly polarized pulse propagates at an angle $\theta$ to $z$, its field at the atom contains the fractions $|\epsilon_\pi|^2=\sin^2\theta/2$ of $\pi$ light and $|\epsilon_-|^2=\sin^4(\theta/2)$ of $\sigma^{-}$ light, $1.5\times10^{-4}$ and $5.8\times10^{-9}$ at $\theta=1^\circ$. The $\pi$ component drives the bright state $|F=2,m_F=2\rangle$ to $|F'=2,m_{F'}=2\rangle$ and $|F'=3,m_{F'}=2\rangle$, and the $\sigma^{-}$ component drives it to the states with $m_{F'}=1$. From these states, the atom can emit a detected photon and end outside the bright state, for example in $|F=1,m_F=1\rangle$ or $|F=2,m_F=1\rangle$. Such a population error is not contained in $\Vbar$.

We evaluate this error with a master equation for the 24 levels of the D2 line~\cite{steck2001}, with dipole elements from the Clebsch--Gordan coefficients, the hyperfine splittings, and free-space decay in all three polarization channels. As in Section~\ref{sec:amp}, the cavity is eliminated adiabatically, and each $\sigma^{+}$ transition decays into it with its line strength and its detuning from the cavity. The pulse and the gate are those of the main text. We compute the fraction $\ell$ of detected photons after which the bright atom is not in $|F=2,m_F=2\rangle$ and average it over each design's cloud, weighted with the coincidences of the reduced model. Because each photon of a two-click herald comes from a different atom, the herald fidelity falls by $\Delta F\simeq-2\bar\ell$. For the atom in the other qubit state, we compute the change of $1-s$. At $\theta=0$, the bright atom stays in the cycling transition ($\ell=0$), and the model reproduces $1-s$ of Section~\ref{sec:amp} to within 10\%.

At $\theta=1^\circ$, $\bar\ell=0.74$--$0.93\times10^{-4}$ for the six designs (Table~\ref{tab:pol}), so that the fidelity falls by 1.5--$1.9\times10^{-4}$, and $1-s$ changes by less than $3\times10^{-7}$. Both are small compared with the infidelity of every design at its target. The error grows in proportion to the impure power, with $\ell\simeq 0.5$--$0.6\,|\epsilon_\pi|^2$ and $0.2$--$0.3\,|\epsilon_-|^2$ for $C=1$--5, so that $\Delta F$ stays below $10^{-3}$ for $|\epsilon_\pi|^2\lesssim8\times10^{-4}$, or tilts up to about $2^\circ$. A tilt is not the only source of impure polarization: the pulse light reflected and scattered by the nanobeam adds field components at the atom that depend on the geometry and the illumination, which we do not model. The polarization at the atom should therefore be characterized for the chosen illumination.

\begin{table}[t]
\caption{\label{tab:pol}Population error from a $1^\circ$ tilt of the excitation pulse.$^{a}$}
\centering
\setlength{\tabcolsep}{4pt}
\small
\begin{tabular}{lcccc}
\hline\hline
 & $\bar\ell$ & range & $-\Delta F$ & $\Delta(1-s)$ \\
 & ($10^{-4}$) & ($10^{-4}$) & ($10^{-4}$) & ($10^{-7}$) \\
\hline
A & 0.79 & 0.63--0.92 & 1.6 & 2.5 \\
B & 0.87 & 0.63--1.03 & 1.7 & 1.7 \\
C & 0.90 & 0.62--1.11 & 1.8 & 1.2 \\
D & 0.74 & 0.62--0.86 & 1.5 & 2.7 \\
E & 0.86 & 0.63--1.01 & 1.7 & 1.9 \\
F & 0.93 & 0.57--1.38 & 1.9 & 0.3 \\
\hline\hline
\end{tabular}
\par\vspace{3pt}
\begin{minipage}{\columnwidth}
\footnotesize $^{a}$$\bar\ell$: coincidence-weighted mean over the cloud of the fraction of detected photons after which the bright atom is not in $|F=2,m_F=2\rangle$; ``range'': its lowest and highest values over the cloud; $\Delta F\simeq-2\bar\ell$; $\Delta(1-s)$: the change of the loss from the other qubit state.
\end{minipage}
\end{table}

\section{Optimization from the Uncut Cavity}
\label{sec:seed}

\begin{figure*}[t]
\centering
\includegraphics[width=\textwidth]{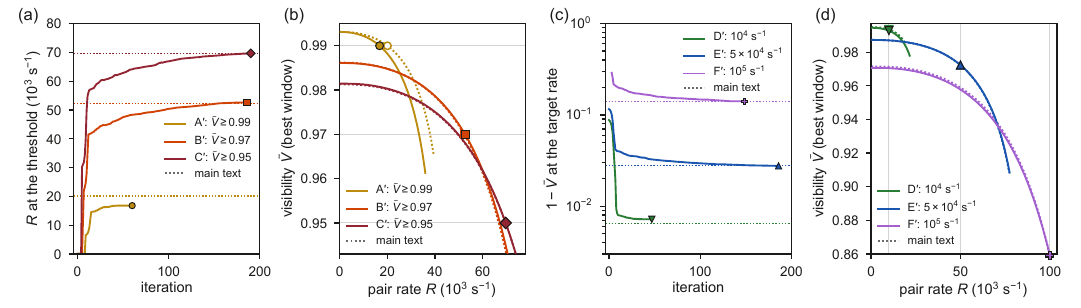}
\caption{\label{fig:seed}Optimization from the uncut cavity. (a)~Pair rate at the threshold per iteration for A$'$--C$'$, started from the uncut cavity, which meets no threshold ($R=0$) until the visibility ceiling has been raised, and (b)~their visibility versus pair rate, taking at each rate the best window up to 30~ns. (c)~$1-\Vbar$ at the target rate per iteration for D$'$--F$'$ and (d)~their visibility versus pair rate. Dotted lines show the designs of the main text: their final values in (a) and (c), and their fronts in (b) and (d), with open markers at their targets. Filled markers show A$'$--F$'$ at their targets, and faint lines mark the targets.}
\end{figure*}

The optimizations of the main text start from the hand-tuned cut that performs best at each target, except D and F, which start from the $n=8$ and $n=3$ cuts. To test whether this start is needed, we repeat the six optimizations from the conventional cavity of Section~\ref{sec:reduced} before any periods are removed, with the same objectives, parametrization, penalties, and optimizer, and label the resulting designs A$'$--F$'$ (Fig.~\ref{fig:seed} and Table~\ref{tab:seed}). All of them keep their smallest features above 86~nm. The uncut cavity has $Q=50\,714$, $\beta=0.964$, and $\langle C\rangle=38$. At this cooperativity, the per-atom errors, mostly re-excitation during the pulse ($\langle q\rangle=3.5\%$), limit its visibility to $\Vbar_{\max}=0.912$. It therefore meets none of the visibility thresholds, and the runs for A$'$--C$'$ begin on the infeasible branch of the loss (Section~\ref{sec:opt}), which raises the visibility ceiling until the threshold is met after 5--9 iterations [Fig.~\ref{fig:seed}(a)]. At $R_0=10^{4}$ and $5\times10^{4}$~s$^{-1}$, it reaches $\Vbar=0.912$ and 0.884, respectively, and it does not reach $10^{5}$~s$^{-1}$ [Fig.~\ref{fig:seed}(c)].

\begin{figure}[t]
\centering
\includegraphics[width=\columnwidth]{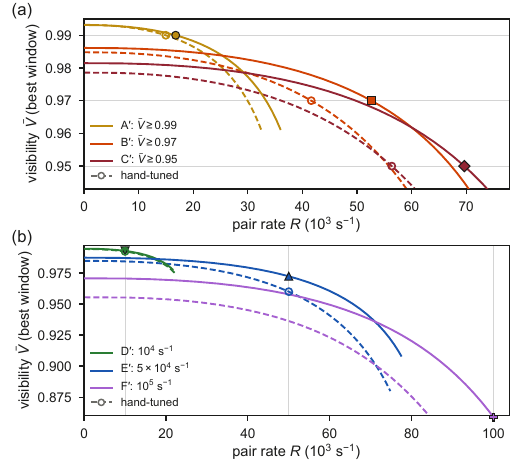}
\caption{\label{fig:seedhand}Designs from the uncut cavity and hand-tuned cuts. Visibility versus pair rate for A$'$--F$'$ (solid) and the hand-tuned cuts of the main text (dashed), as in Figs.~2(c) and 3(c): (a)~A$'$--C$'$ with the cuts $n=8$, 5, and 4, and (b)~D$'$--F$'$ with the cuts $n=9$, 5, and 2. Filled markers show A$'$--F$'$ at their targets, and open circles the cuts at the same targets; the cut $n=2$ lies below the plotted range at $10^{5}$~s$^{-1}$. Faint lines mark the targets.}
\end{figure}

All six designs outperform the hand-tuned cuts of the main text at their targets (Fig.~\ref{fig:seedhand}). B$'$, C$'$, E$'$, and F$'$ reach the targets of B, C, E, and F to within 0.7\% in rate and 0.3\% in $1-\Vbar$, with nearly the same mean and relative spread of the cooperativity, and their visibility--rate fronts nearly coincide with those of the main-text designs [Figs.~\ref{fig:seed}(b) and \ref{fig:seed}(d)]. At these targets, the hand-tuned start is therefore not needed. Because the optimizer is deterministic, these pairs of runs also measure how much the result depends on the start. At the two highest-visibility targets, the runs from the uncut cavity end lower. A$'$ reaches $1.68\times10^{4}$~s$^{-1}$ at $\Vbar\geq0.99$, 16\% below A but 12\% above the hand-tuned cut for this target, and D$'$ reaches $\Vbar=0.9928$ at $10^{4}$~s$^{-1}$, so that its $1-\Vbar$ lies 12\% above that of D and 6\% below that of the cut. Both raise $\beta$ at least as much as A and D, but narrow the spread of $C$ less, to $\sigma_C/\langle C\rangle=0.77$ and 0.78, against 0.69.

\begin{table}[t]
\caption{\label{tab:seed}Optimizations from the uncut cavity.$^{a}$}
\centering
\setlength{\tabcolsep}{2.2pt}
\small
\begin{tabular}{lcccccccc}
\toprule
 & & & & & & \multicolumn{3}{c}{value at the target} \\
\cmidrule(lr){7-9}
 & target & $Q$ & $\beta$ & $\langle C\rangle$ & $\frac{\sigma_C}{\langle C\rangle}$ & A$'$--F$'$ & A--F & cut \\
\midrule
uncut & -- & 50\,714 & 0.964 & 38.4 & 0.78 & -- & -- & -- \\
A$'$ & 0.99 & 1\,561 & 0.992 & 1.24 & 0.77 & 16.8 & 20.1 & 15.0 \\
B$'$ & 0.97 & 4\,233 & 0.994 & 3.84 & 0.69 & 52.6 & 52.3 & 41.6 \\
C$'$ & 0.95 & 6\,206 & 0.995 & 5.58 & 0.70 & 69.7 & 69.6 & 56.4 \\
D$'$ & $10^{4}$ & 1\,116 & 0.994 & 0.76 & 0.78 & 0.9928 & 0.9936 & 0.9924 \\
E$'$ & $5\times10^{4}$ & 3\,826 & 0.993 & 3.40 & 0.69 & 0.9724 & 0.9723 & 0.9600 \\
F$'$ & $10^{5}$ & 22\,320 & 0.996 & 9.83 & 0.75 & 0.8590 & 0.8590 & 0.7815 \\
\bottomrule
\end{tabular}
\par\vspace{3pt}
\begin{minipage}{\columnwidth}
\footnotesize $^{a}$The target is $\Vth$ for A$'$--C$'$ and $R_0$ (in s$^{-1}$) for D$'$--F$'$. The columns $Q$ to $\sigma_C/\langle C\rangle$ describe the uncut cavity and A$'$--F$'$. The value at the target, $R$ (in $10^{3}$~s$^{-1}$) at a visibility threshold and $\Vbar$ at a rate, is given for A$'$--F$'$, for the designs of the main text, and for the hand-tuned baselines of these (Table~1).
\end{minipage}
\end{table}

\section{Sensitivity to the Trap, Loss, and Disorder}
\label{sec:sens}

We change the cloud or the loss of each device while keeping its simulated cavity field and tweezer potential, or re-simulate it with disordered holes, and score every device at its target with the objective of the optimizations (Table~\ref{tab:sens}).

\textit{Sampling.} Over eight scrambled Sobol sequences, the figures of merit, $R$ at a threshold or $1-\Vbar$ at a rate, vary by at most 0.14\% (standard deviation), and 150 instead of 75 bins in $\ln C$ change them by at most 1.0\%.

\textit{Spread of the cooperativity.} To separate the contributions to $\sigma_C/\langle C\rangle$, we keep the atom at the cloud mean along all but one axis. For the hand-tuned cuts, the motion along the beam alone gives 0.69, across it 0.18, and vertically 0.46, against 0.80 for the full cloud: the standing wave along the beam dominates, and the vertical decay of $C$, over 68~nm at the cloud mean, against a vertical cloud width of 29~nm, contributes most of the rest. The designs keep the axial spread (0.67--0.68), but $C$ decays more slowly above them, over 83--91~nm, which lowers the vertical spread to 0.37--0.41 and the full spread to 0.69--0.70 for A--E. F keeps the vertical decay of the cuts and narrows its spread less, to 0.75.

\textit{Temperature.} We redraw the Boltzmann cloud of each simulated trap at 15, 50, and 200~$\mu$K. At 15~$\mu$K, $\sigma_C/\langle C\rangle$ falls to 0.27--0.29 for A--E, against 0.35 for the cuts, and at 200~$\mu$K it rises to 0.83--0.84, against 0.96--0.98. Every design keeps its advantage over its baseline at all four temperatures. Each attempt heats the atom by photon recoil, by $2E_r/(3k_B)=0.12~\mu$K per scattered photon, or a few tenths of a microkelvin to about $1~\mu$K per attempt including optical pumping. Because heating to 200~$\mu$K lowers the rate of A by 28\%, the atom must be re-cooled every few tens of attempts, as in Ref.~\cite{vanleent2022}, which lengthens the attempt period and lowers all rates by the same factor.

\textit{Trap.} A static offset of the trap from the antinode on which it is placed, by 25~nm along or across the beam, changes $R$ or $1-\Vbar$ by at most 1.4\% (1.8\% for E), and by 50~nm by at most 4.0\% for A--C and 5.2\% for D--F, against at most 2.1\% for the cuts. The trap can be switched off during the emission, as assumed in the main text, because at 100~$\mu$K the atom moves by only $\sim$3~nm in 30~ns. An atom loaded into the next antinode of the tweezer standing wave, about 420~nm higher, couples two to three orders of magnitude more weakly and is rarely detected, which lowers the rate in proportion to such loading and leaves $\Vbar$ nearly unchanged; we assume loading into the first antinode. For the attraction of the surface, we scale the Casimir--Polder coefficients of Cs above Si$_3$N$_4$~\cite{kim2019} to Rb with the perfect-conductor $C_3$ and the static polarizabilities~\cite{derevianko1999}. At the trap center, about 200~nm above the slab, this gives $h\times79$~kHz, or $3.8~\mu$K, and the perfect-conductor limit gives $20~\mu$K, compared with the 1.63-mK trap. With the vertical trap curvature, the trap moves toward the surface by 0.4~nm (1.9~nm in the perfect-conductor limit), which raises $\langle C\rangle$ by 0.6\% (3\%).

\textit{Intrinsic loss.} An intrinsic loss rate $\omega/Q_i$ adds to $\kappa$ and lowers $\beta$ and $C$ by the factor $\kappa/(\kappa+\omega/Q_i)$. At $Q_i=10^{5}$, A--C lose 2.4\%--11.6\% of their rate, and their gains over the baselines grow as $Q_i$ falls, to 44\%--52\% at $Q_i=10^{4}$, because the designs are more strongly coupled than their baselines. D lowers $1-\Vbar$ below its baseline by 16\%--23\% for $Q_i=10^{4}$--$10^{5}$, and E reaches $5\times10^{4}$~s$^{-1}$ down to $Q_i=3\times10^{4}$, where its baseline does not. F operates close to its largest rate, with a window that keeps 94\% of the pairs, so that it reaches $10^{5}$~s$^{-1}$ only for $Q_i\gtrsim7\times10^{5}$, and its baseline only above $2\times10^{6}$.

\textit{Disorder.} We move every hole along the beam and change both of its semi-axes by independent normal errors of 1~nm rms, and simulate three such realizations of each device at its own resonance, as for the etch bias. The resonance shifts by at most 0.1~nm. A--C lose 0.5\%--2.1\% of their rate, against up to 4.1\% for their baselines, and D and E raise $1-\Vbar$ by at most 0.3\% and 2.3\%, against 0.3\% and 5.6\% for their baselines. F, which operates close to its largest rate, reaches $10^{5}$~s$^{-1}$ in two of the three realizations, with $1-\Vbar$ higher by 14\%--23\%, and its baseline in none.

\begin{table*}[t]
\caption{\label{tab:sens}Figures of merit of the designs and their baselines under changes of the cloud, the loss, and the holes.$^{a}$}
\centering
\setlength{\tabcolsep}{4pt}
\small
\begin{tabular}{lcccccccccc}
\toprule
 & & \multicolumn{3}{c}{temperature ($\mu$K)} & \multicolumn{2}{c}{50-nm offset} & \multicolumn{3}{c}{$Q_i$} & \\
\cmidrule(lr){3-5}\cmidrule(lr){6-7}\cmidrule(lr){8-10}
 & nominal & 15 & 50 & 200 & along & across & $10^{5}$ & $3\times10^{4}$ & $10^{4}$ & disorder \\
\midrule
$n=8$ & 15.0 & 45.2 & 21.1 & 10.4 & 14.7 & 14.7 & 14.5 & 13.5 & 11.0 & 14.9$\pm$0.1 \\
A & 20.1 & 55.6 & 28.3 & 14.4 & 19.3 & 19.5 & 19.6 & 18.5 & 15.8 & 19.9$\pm$0.1 \\
$n=5$ & 41.6 & 95.3 & 52.7 & 32.4 & 41.1 & 41.4 & 37.6 & 30.1 & 17.3 & 40.7$\pm$0.3 \\
B & 52.3 & 111.1 & 66.6 & 40.8 & 51.1 & 51.2 & 48.3 & 40.6 & 26.0 & 51.8$\pm$0.1 \\
$n=4$ & 56.4 & 110.7 & 67.7 & 46.4 & 55.8 & 56.4 & 48.3 & 34.8 & 16.3 & 54.4$\pm$0.5 \\
C & 69.6 & 124.9 & 84.1 & 57.2 & 68.4 & 68.6 & 61.6 & 47.1 & 24.8 & 68.6$\pm$0.4 \\
\midrule
$n=9$ & 0.9924 & 0.9940 & 0.9935 & 0.9897 & 0.9923 & 0.9922 & 0.9923 & 0.9920 & 0.9907 & 0.9924$\pm$0.0000 \\
D & 0.9936 & 0.9946 & 0.9944 & 0.9914 & 0.9934 & 0.9934 & 0.9935 & 0.9934 & 0.9929 & 0.9935$\pm$0.0000 \\
$n=5$ & 0.9600 & 0.9815 & 0.9722 & 0.9416 & 0.9590 & 0.9595 & 0.9500 & -- & -- & 0.9580$\pm$0.0004 \\
E & 0.9723 & 0.9848 & 0.9802 & 0.9568 & 0.9708 & 0.9713 & 0.9686 & 0.9539 & -- & 0.9718$\pm$0.0001 \\
$n=2$ & 0.7815 & 0.9258 & 0.8040 & 0.7668 & 0.7789 & 0.7916 & -- & -- & -- & -- \\
F & 0.8590 & 0.9565 & 0.8873 & 0.8206 & 0.8561 & 0.8602 & -- & -- & -- & 0.8326$\pm$0.0085$^{b}$ \\
\bottomrule
\end{tabular}
\par\vspace{3pt}
\begin{minipage}{\textwidth}
\footnotesize $^{a}$$R$ (in $10^{3}$~s$^{-1}$) at the threshold for A--C and $\Vbar$ at the target rate for D--F; nominal: 100~$\mu$K, the trap on its antinode, no intrinsic loss, and no disorder. Offsets: the trap displaced along or across the beam, the worse of the two signs. Disorder: mean and standard deviation over three realizations with 1-nm rms errors of every hole position along the beam and semi-axis; $^{b}$mean of the two realizations that reach the target. ``--'': the target is not reached. Rows $n$: the hand-tuned baseline of each design.
\end{minipage}
\end{table*}

\bibliographystyle{apsrev4-2}
\bibliography{references}